\documentclass{article}
\usepackage{iclr2027_conference,times}

\usepackage{amsmath,amsfonts,bm}

\def\eqref#1{equation~\ref{#1}}

\def\1{\bm{1}}

\DeclareMathAlphabet{\mathsfit}{\encodingdefault}{\sfdefault}{m}{sl}
\SetMathAlphabet{\mathsfit}{bold}{\encodingdefault}{\sfdefault}{bx}{n}

\usepackage{booktabs}
\usepackage{graphicx}
\usepackage{xcolor}
\usepackage{flafter}
\usepackage{placeins}
\usepackage{hyperref}
\usepackage{url}

\newif\iforiginalfigures
\originalfiguresfalse
\iforiginalfigures
  \newcommand{\realworldfigpath}{figures/real_world}
\else
  \newcommand{\realworldfigpath}{figures_fast/real_world}
\fi

\newif\ifrevisionblue
\revisionbluefalse
\definecolor{revisionblue}{rgb}{0,0,1}
\DeclareRobustCommand{\revblue}[1]{\ifrevisionblue\textcolor{revisionblue}{#1}\else#1\fi}
\newcommand{\revisionmath}{\ifrevisionblue\color{revisionblue}\fi}
\title{FocusMe: Bone-Conduction-Guided Speech Enhancement in Challenging Acoustic Scenarios}

\author{%
  \normalfont\ifdefined\XeTeXversion\fontfamily{lmr}\selectfont\fi
  \textbf{Xianlong Liu}$^{1,*}$,
  \textbf{Rongliang Liu}$^{1,*}$,
  \textbf{Aihua Zou}$^{1}$,
  \textbf{Shilin Zeng}$^{1}$,
  \textbf{Kai Li}$^{2,3}$
  \textbf{\& Wei Shi}$^{1,\dagger}$\\
  1. Timekettle AI Lab, Shenzhen, China\\
  2. Department of Computer Science and Technology, Institute for AI,\\
  BNRist, Tsinghua University, Beijing 100084, China\\
  3. Tsinghua Laboratory of Brain and Intelligence (THBI),\\
  IDG/McGovern Institute for Brain Research, Tsinghua University, Beijing 100084, China\\
  \small\texttt{\{nick.liu,rongliang.liu,kerry.zou,nars.zeng,ryan.shi\}@timekettle.co}\\
  \small\texttt{li-k24@mails.tsinghua.edu.cn}
}

\usepackage{etoolbox}
\makeatletter
\patchcmd{\@maketitle}{Anonymous authors\\Paper under double-blind review}{\@author}%
  {}{\PackageError{FocusMe}{Cannot replace the anonymous author block}{}}
\makeatother

\begin{document}

\ClearShipoutPictureBG
\maketitle
\lhead{Accepted at ICLR 2027}
\begingroup
\renewcommand{\thefootnote}{\fnsymbol{footnote}}
\footnotetext[1]{Xianlong Liu and Rongliang Liu contributed equally to this work. $^{\dagger}$Corresponding author.}
\endgroup

\begin{abstract}
Recovering a wearer's speech from an air-conduction (AC) mixture requires both suppressing interference and identifying the target speaker, particularly when the interference includes other voices. We propose FocusMe, a causal speech enhancement system that uses synchronized bone-conduction (BC) speech for two complementary purposes: acoustic reconstruction and enrollment-free speaker conditioning. Cross-Attention Feature Fusion retrieves BC information relevant to the AC mixture and adaptively combines the two signals, while a causal extractor supplies frame-level BC speaker representations to the reconstruction network. The system is trained jointly for speech reconstruction and speaker classification. Across 13 test conditions constructed from ABCS and ESMB, FocusMe achieves the best average perceptual quality, intelligibility, and recognition accuracy among the compared systems, reducing mean character error rate from 22.85\% for DCCRN to 17.03\%. These results demonstrate the effectiveness of jointly exploiting BC speech for acoustic reconstruction and speaker conditioning under severe noise and competing speech.
\end{abstract}

\section{Introduction}
\label{sec:introduction}

In wearable devices, recovering the wearer's voice requires suppressing environmental noise and competing speakers while preserving speech quality and intelligibility~\citep{he2023vibvoice}. Air-conduction (AC) microphones capture full-band speech, but strong background noise can obscure the acoustic details needed for reconstruction~\citep{wang2022sensorfusion}. Competing speech introduces a further challenge: the system must determine which speaker to preserve, even though both target and interfering voices share speech-like structure. This requires a cue that identifies the target speaker~\citep{zmolikova2017speakeraware}.

Target-speaker extraction (TSE) provides this cue by conditioning speech recovery on information about the desired speaker. Enrollment-based approaches derive a speaker representation from a separately recorded utterance and use it as a speaker cue for extraction~\citep{zmolikova2017speakeraware,wang2019voicefilter,ge2020spexplus}. Short or noisy enrollment utterances can weaken the target representation~\citep{veluri2024lookonce}, while variation across utterances from the same speaker can affect extraction reliability~\citep{sato2022strategies}.

Bone-conduction (BC) sensors capture speech-induced vibrations through the wearer's skull and tissues, providing a synchronized observation of the wearer's speech that is less sensitive to airborne noise and competing speech~\citep{wang2022sensorfusion,he2023vibvoice}. Existing systems combine BC and AC signals through learned cross-modal fusion~\citep{yu2019timedomain,wang2022mminet,wang2022sensorfusion,wu2026dbmif,he2023vibvoice}. However, high-frequency attenuation limits the spectral detail available in BC speech, making its contribution to reconstruction uneven across frequency bands~\citep{wang2022sensorfusion}. These fusion-based approaches primarily learn joint acoustic representations, leaving the target-speaker cue implicit rather than explicitly supervised. Under competing speech, target selection therefore relies on acoustic reconstruction without an explicit speaker-discriminative objective.

To address these limitations, we propose FocusMe, a causal AC--BC speech enhancement framework that combines acoustic fusion with an explicit, enrollment-free conditioning cue. As shown in Figure~\ref{fig:focusme_architecture}, a frame-level speaker embedding (FSE) extractor learns speaker representations from synchronized BC speech and provides time-aligned speaker cues to the reconstruction backbone. A Cross-Attention Feature Fusion (CAFF) module uses AC features to retrieve complementary BC information and adaptively fuses the modalities for complex-domain reconstruction. We jointly train the FSE extractor and reconstruction backbone with speaker classification and speech reconstruction objectives, allowing BC speech to provide both complementary acoustic information and speaker-discriminative cues.

Experiments on ABCS~\citep{wang2023abcs} and ESMB~\citep{wang2022sensorfusion} show improvements in speech quality, intelligibility, and recognition accuracy. At SNR $-15$~dB and SIR $-10$~dB, the most challenging test condition, FocusMe reduced character error rate (CER) by $26.9\%$ relative to DCCRN~\citep{wang2022sensorfusion}. These results support the benefit of combining acoustic fusion with BC-derived speaker conditioning for perceptual quality, intelligibility, and recognition.

\section{Related Work}
\label{sec:related_work}

\subsection{Target-Speaker Extraction}
\label{sec:related_tse}

Target-speaker extraction uses auxiliary cues to recover a desired voice from a speech mixture. These cues can encode speaker characteristics, spatial location, or visual information such as lip movements~\citep{zmolikova2023overview,li2026hive,li2026dolphin,li2025advances,li2024iianet,li2024ctcnet}. Enrollment-based methods derive speaker information from a reference utterance and use it as a speaker cue for extraction~\citep{zmolikova2017speakeraware,wang2019voicefilter,ge2020spexplus}. Recent work studies the reliability and acquisition of enrollment cues under varied recording conditions~\citep{sato2022strategies,veluri2024lookonce,shen2025listen}. These approaches still require a separate reference recording. FocusMe instead derives frame-level conditioning representations from BC speech recorded synchronously with the AC mixture, eliminating the need for a separate enrollment utterance.

\subsection{Bone-Conduction-Assisted Speech Enhancement}
\label{sec:related_bc}

BC sensing reduces sensitivity to airborne interference, but attenuates the high-frequency components needed for natural speech reproduction~\citep{wang2022sensorfusion}. Bandwidth extension methods such as EBEN reconstruct wideband speech from noise-resilient body-conduction recordings~\citep{hauret2023eben}. Joint AC-BC enhancement combines complementary information from both signals~\citep{yu2019timedomain,wang2022mminet,wang2022sensorfusion,he2023vibvoice}.
Recent approaches further develop cross-modal interaction and representation learning. DBMIF combines iterative attention, gated information exchange, and a balanced-interaction bottleneck to refine AC-BC representations~\citep{wu2026dbmif}. BiNet uses separate encoders and contrastive regularization to encourage similarity between the two modalities in a shared embedding space~\citep{li2025binet}. MBENet also applies BC-AC fusion specifically to target-speaker extraction~\citep{zhang2025mbenet}. These studies establish acoustic fusion and cross-modal representation learning as important components of BC-assisted speech recovery. FocusMe combines adaptive spectral fusion with a dedicated BC branch that produces speaker cues. Its frame-level speaker classification objective explicitly supervises speaker discrimination, while CAFF retrieves complementary BC information for AC reconstruction.

\section{FocusMe}
\label{sec:method}

\subsection{Overall Pipeline}
\label{sec:formulation}

FocusMe recovers the target speaker's clean AC speech from an audio mixture guided by synchronized BC speech. The mixture is
\begin{equation}
 \mathbf{x}_{\mathrm{ac}}=\mathbf{s}+\mathbf{n}+\mathbf{i},
 \label{eq:air_mixture}
\end{equation}
where $\mathbf{s}$, $\mathbf{n}$, $\mathbf{i}$ denote target speech, background noise, and interfering speech.

\begin{figure}[!htbp]
  \centering
  \includegraphics[width=\textwidth]{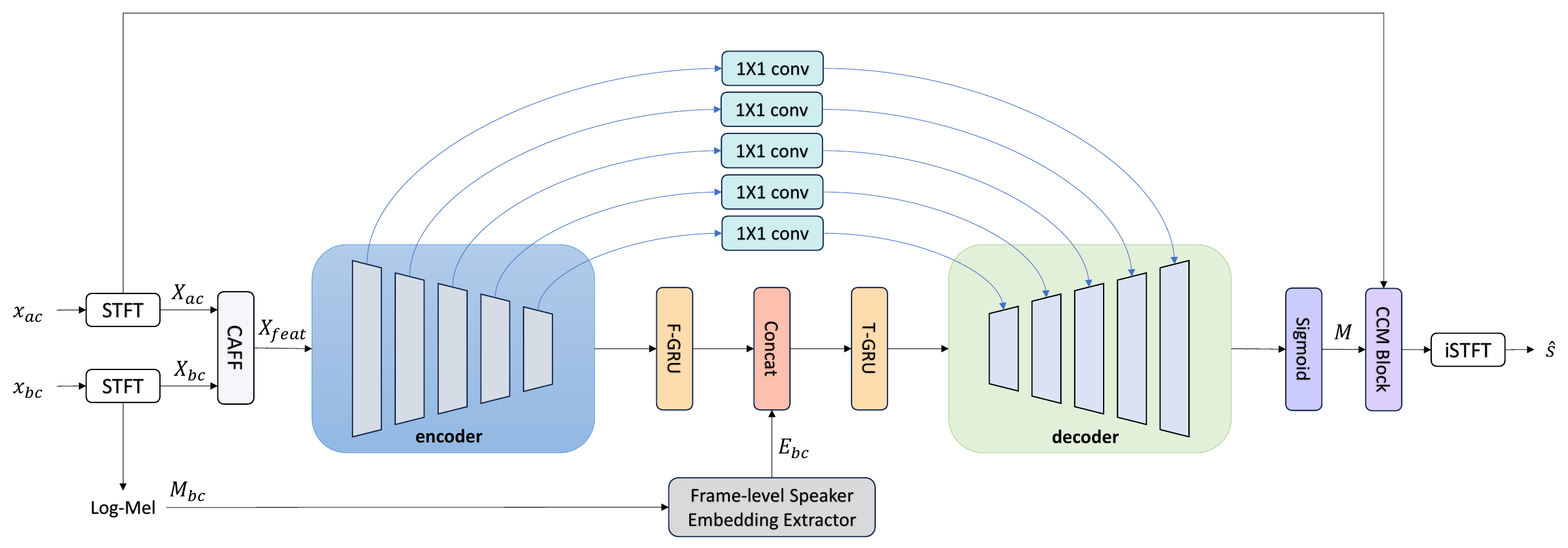}
  \caption{Overall pipeline of FocusMe. The audio encoder produces AC and BC spectra for CAFF. In parallel, the FSE extractor provides speaker embeddings to the reconstruction backbone, whose predictions are converted to speech by the audio decoder.}
  \label{fig:focusme_architecture}
\end{figure}

As shown in Figure~\ref{fig:focusme_architecture}, an audio encoder applies an STFT to $\mathbf{x}_{\mathrm{ac}}$ and $\mathbf{x}_{\mathrm{bc}}$, yielding the real/imaginary components $\mathbf{X}_{\mathrm{ac}},\mathbf{X}_{\mathrm{bc}}\in\mathbb{R}^{T\times F\times 2}$, where $T$ and $F$ are the numbers of time frames and frequency bins. CAFF fuses them into acoustic features $\mathbf{X}_{\mathrm{feat}}\in\mathbb{R}^{T\times F\times 6}$. In parallel, the frame-level speaker embedding (FSE) extractor maps BC log-Mel features $\mathbf{M}_{\mathrm{bc}}\in\mathbb{R}^{C_m\times T}$ to aligned embeddings $\mathbf{E}_{\mathrm{bc}}\in\mathbb{R}^{D_e\times T}$, with $C_m$ and $D_e$ the Mel-bin and embedding widths. The reconstruction backbone processes $\mathbf{X}_{\mathrm{feat}}$ with $\mathbf{E}_{\mathrm{bc}}$ injected into its temporal bottleneck to predict reconstruction coefficients $\mathbf{M}\in\mathbb{R}^{C_o\times T\times F}$, where $C_o$ is the number of coefficients per time--frequency bin. Finally, the audio decoder combines $\mathbf{M}$ with $\mathbf{X}_{\mathrm{ac}}$ through masking and inverse STFT (iSTFT) to recover the estimated speech $\widehat{\mathbf{s}}\in\mathbb{R}^{L}$.

\subsection{Cross-Attention Feature Fusion (CAFF)}
\label{sec:caff}

\begin{figure}[!htbp]
\centering
\includegraphics[width=\textwidth]{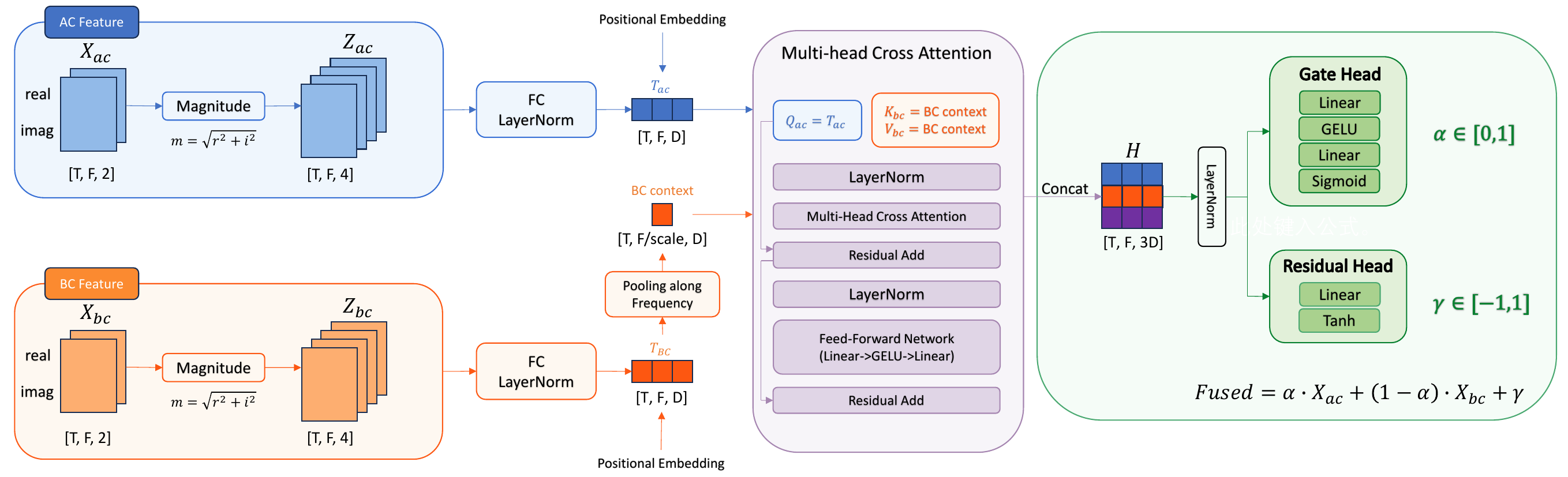}
\caption{CAFF uses position-augmented tokens to retrieve pooled BC information with AC queries, then fuses the spectra through a learned gate and bounded residual.}
\label{fig:caff_detail}
\end{figure}

CAFF uses AC features to query a compact BC representation and learns a per-bin modality combination (Figure~\ref{fig:caff_detail}).

For modality $m\in\{\mathrm{ac},\mathrm{bc}\}$, let $\mathbf{X}_{m,\mathrm{r}},\mathbf{X}_{m,\mathrm{i}}\in\mathbb{R}^{T\times F}$ be the real and imaginary components and $\mathbf{X}_{m,\mathrm{mag}}=|\mathbf{X}_m|$. We form four-channel features
\begin{equation}
\mathbf{Z}_m=[\mathbf{X}_{m,\mathrm{r}},\mathbf{X}_{m,\mathrm{i}},\mathbf{X}_{m,\mathrm{mag}},\log(1+\mathbf{X}_{m,\mathrm{mag}})]
\end{equation}
and map them per time--frequency bin to tokens $\mathbf{T}_m\in\mathbb{R}^{T\times F\times D}$ by a pointwise projection ($\mathbf{W}_m\in\mathbb{R}^{D\times 4}$, bias $\mathbf{b}_m$) plus positional embeddings $\mathbf{P}_m$:
\begin{equation}
\mathbf{T}_m=\mathcal{N}(\mathbf{Z}_m\mathbf{W}_m^{\top}+\mathbf{b}_m)+\mathbf{P}_m,
\end{equation}
where $D$ is the token width, $\mathbf{P}_m$ matches the projected tokens, and $\mathcal{N}$ is channel-wise layer normalization~\citep{ba2016layer}.

To retrieve BC information for each AC bin, we use $\mathbf{Q}_{\mathrm{ac}}=\mathbf{T}_{\mathrm{ac}}$ as queries and adaptively average-pool $\mathbf{T}_{\mathrm{bc}}$ to $F_s$ frequency bins for keys and values $\mathbf{K}_{\mathrm{bc}},\mathbf{V}_{\mathrm{bc}}\in\mathbb{R}^{T\times F_s\times D}$. Cross-attention along frequency within each frame, followed by attention and feed-forward residual blocks, produces AC-aligned features
\begin{align}
\widetilde{\mathbf{C}}&=\mathbf{Q}_{\mathrm{ac}}+\mathcal{D}\!\left(\mathcal{A}\!\left(\mathcal{N}(\mathbf{Q}_{\mathrm{ac}}),\mathcal{N}(\mathbf{K}_{\mathrm{bc}}),\mathcal{N}(\mathbf{V}_{\mathrm{bc}})\right)\right),\\
\mathbf{C}'&=\widetilde{\mathbf{C}}+\mathcal{D}\!\left(\mathcal{H}\!\left(\mathcal{N}(\widetilde{\mathbf{C}})\right)\right),
\end{align}
where $\mathcal{A}$ is multi-head attention, $\mathcal{H}$ a two-layer feed-forward network, and $\mathcal{D}$ dropout. The residual AC queries keep $\mathbf{C}'$ on the AC frequency grid, so attention only adds pooled BC information while the unpooled BC tokens remain available for fusion. Concatenating the AC-aligned features with the original tokens gives $\mathbf{H}\in\mathbb{R}^{T\times F\times 3D}$:
\begin{equation}
\mathbf{H}=\mathcal{N}(\operatorname{Concat}(\mathbf{T}_{\mathrm{ac}}, \mathbf{T}_{\mathrm{bc}}, \mathbf{C}')).
\end{equation}
A gate head $g:\mathbb{R}^{3D}\rightarrow\mathbb{R}^{D}\rightarrow\mathbb{R}$ (two linear layers separated by GELU) predicts the relative modality contribution, and a residual head $r:\mathbb{R}^{3D}\rightarrow\mathbb{R}^{2}$ predicts a two-channel correction:
\begin{equation}
\boldsymbol{\alpha}=\sigma(g(\mathbf{H})),\qquad \boldsymbol{\gamma}=\eta\tanh(r(\mathbf{H})),
\end{equation}
with $\boldsymbol{\alpha}\in(0,1)^{T\times F}$, $\boldsymbol{\gamma}\in(-\eta,\eta)^{T\times F\times 2}$, $\eta>0$ bounding the residual, and the gate shared across real and imaginary channels. The fused spectrum and final features are
\begin{align}
Fused&=\boldsymbol{\alpha}\odot\mathbf{X}_{\mathrm{ac}}+(1-\boldsymbol{\alpha})\odot\mathbf{X}_{\mathrm{bc}}+\boldsymbol{\gamma},\\
\mathbf{X}_{\mathrm{feat}}&=\operatorname{Concat}(\mathbf{X}_{\mathrm{ac}},\mathbf{X}_{\mathrm{bc}},Fused)\in\mathbb{R}^{T\times F\times 6},
\label{eq:caff_output}
\end{align}
where $\odot$ broadcasts over channels, so both original spectra are retained alongside their adaptive fusion.

\subsection{Frame-Level Speaker Embedding (FSE) Extractor}
\label{sec:embedding_extractor}

\begin{figure}[!htbp]
\centering
\includegraphics[width=\textwidth]{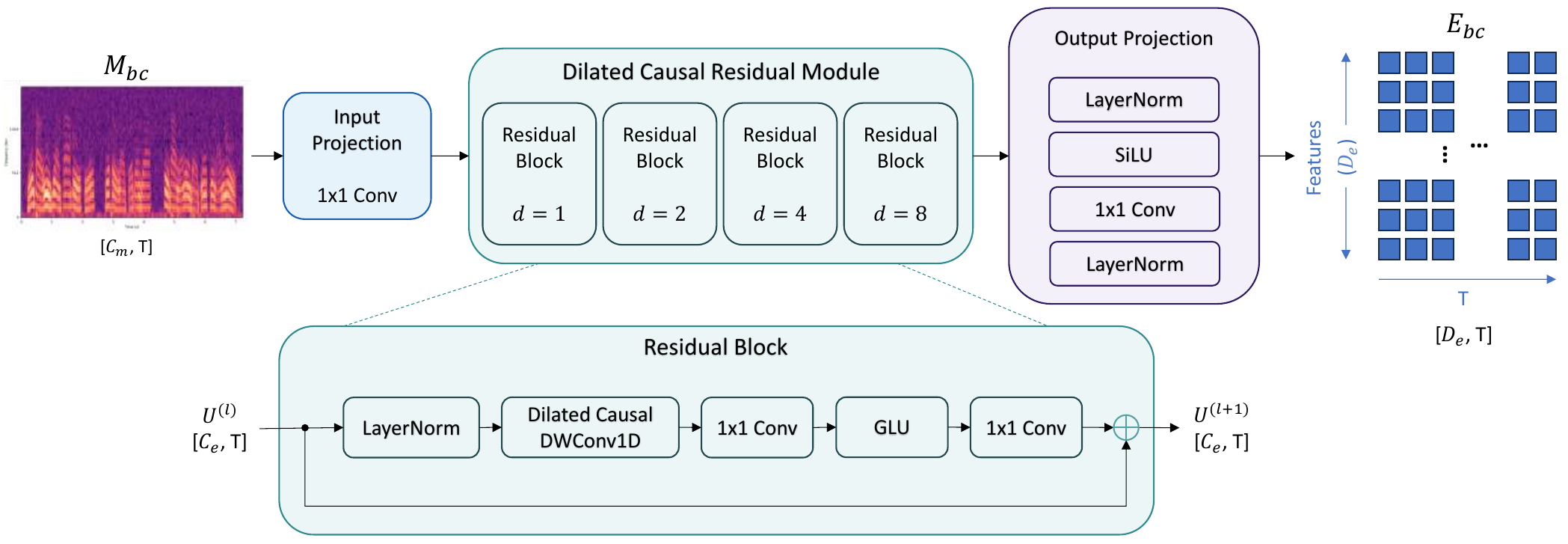}
\caption{The FSE extractor preserves the temporal resolution through causal residual blocks and produces one speaker representation per frame.}
\label{fig:extractor_detail}
\end{figure}

The FSE extractor maps BC log-Mel features $\mathbf{M}_{\mathrm{bc}}$ to frame-level speaker embeddings $\mathbf{E}_{\mathrm{bc}}$, providing a time-aligned speaker cue from the synchronized BC recording without a separate enrollment utterance. The causal temporal convolutions in Figure~\ref{fig:extractor_detail} preserve frame resolution without utterance-level pooling.

A first pointwise projection $\mathcal{P}_0:\mathbb{R}^{C_m}\rightarrow\mathbb{R}^{C_e}$ maps each BC log-Mel frame to a shared feature space of width $C_e$,
\begin{equation}
\mathbf{U}^{(0)}=\mathcal{P}_0(\mathbf{M}_{\mathrm{bc}})\in\mathbb{R}^{C_e\times T},
\end{equation}
and $N_e$ residual blocks aggregate temporal context at full frame resolution. For block $l\in\{1,\ldots,N_e\}$,
\begin{align}
\mathbf{H}^{(l)}&=\mathcal{N}(\mathbf{U}^{(l-1)}),\qquad \mathbf{Z}^{(l)}_1=\mathcal{W}_l(\mathbf{H}^{(l)}),\\
\mathbf{Z}^{(l)}_2&=\operatorname{GLU}(\mathcal{P}^{\mathrm{in}}_l(\mathbf{Z}^{(l)}_1)),\qquad \mathbf{U}^{(l)}=\mathbf{U}^{(l-1)}+\mathcal{P}^{\mathrm{out}}_l(\mathbf{Z}^{(l)}_2),
\end{align}
where $\mathcal{W}_l$ is a depthwise temporal convolution with kernel size $K_e$ and dilation $d_l$, using $(K_e-1)d_l$ left-padded frames so each output depends only on the current and preceding frames; GLU is the gated linear unit; and $\mathcal{P}^{\mathrm{in}}_l:\mathbb{R}^{C_e}\rightarrow\mathbb{R}^{2C_e}$, $\mathcal{P}^{\mathrm{out}}_l:\mathbb{R}^{C_e}\rightarrow\mathbb{R}^{C_e}$ expand channels before gating and return to the residual path. A final projection $\mathcal{P}_e:\mathbb{R}^{C_e}\rightarrow\mathbb{R}^{D_e}$ yields
\begin{equation}
\mathbf{E}_{\mathrm{bc}}=\mathcal{N}\!\left(\mathcal{P}_e\!\left(\operatorname{SiLU}(\mathcal{N}(\mathbf{U}^{(N_e)}))\right)\right),
\end{equation}
so each frame $t$ carries a speaker vector $\mathbf{e}_t\in\mathbb{R}^{D_e}$ aligned with the acoustic features and passed to the temporal bottleneck.

\subsection{Speaker-Conditioned Reconstruction Backbone}
\label{sec:backbone}

The reconstruction backbone predicts coefficients from CAFF features and FSE embeddings using a causal convolutional encoder--decoder with two bottleneck recurrent units: a frequency GRU (F-GRU) models spectral structure within each frame, and a temporal GRU (T-GRU) integrates the speaker cue over time.

The convolutional encoder reads the six channels of $\mathbf{X}_{\mathrm{feat}}$ in channel-first order and extracts local features through $N$ causal 2-D convolutional stages, each applying convolution, batch normalization~\citep{ioffe2015batch}, and ELU activation~\citep{clevert2016elu} while preserving time resolution and halving frequency resolution. Stage $k$ outputs $\mathbf{A}^{(k)}\in\mathbb{R}^{C_k\times T\times F_k}$ with width $C_k$ and frequency resolution $F_k$. At the bottleneck, a bidirectional F-GRU models within-frame frequency dependencies, followed by a layer-normalized projection to $C_N$ channels and residual addition.

Speaker conditioning enters before temporal modeling. Flattening the F-GRU output across channels and frequency gives $\mathbf{R}\in\mathbb{R}^{T\times(C_NF_N)}$, to which the aligned BC embeddings are concatenated:
\begin{equation}
 \mathbf{V}=[\mathbf{R}\Vert\mathbf{E}_{\mathrm{bc}}^{\top}].
 \label{eq:speaker_conditioning}
\end{equation}
A unidirectional T-GRU processes $\mathbf{V}$; its output is projected to $C_NF_N$ dimensions, layer-normalized, and reshaped for residual addition to the acoustic features.

The convolutional decoder restores full frequency resolution with $N$ sub-pixel convolutional stages~\citep{shi2016subpixel}. Let $\mathbf{D}^{(k)}\in\mathbb{R}^{G_k\times T\times J_k}$ denote its stage-$k$ features (width $G_k$, frequency resolution $J_k$), initialized by the bottleneck output with $G_0=C_N$ and $J_0=F_N$. To retain encoder information at each resolution, the decoder uses projected additive skip connections:
\begin{equation}
 \mathbf{D}^{(k)}=\mathcal{U}_k\!\left(\mathbf{D}^{(k-1)}+\mathcal{B}\!\left(\mathcal{P}_k^{\mathrm{skip}}(\mathbf{A}^{(N-k+1)})\right)\right).
\end{equation}
Here $\mathcal{P}_k^{\mathrm{skip}}:\mathbb{R}^{C_{N-k+1}}\rightarrow\mathbb{R}^{G_{k-1}}$ is a pointwise projection, $\mathcal{B}$ batch normalization, and $\mathcal{U}_k$ the sub-pixel stage; matched resolutions satisfy $F_{N-k+1}=J_{k-1}$, and each stage doubles the frequency resolution. Batch normalization and ELU follow every stage except the output stage, which restores $J_N=F$ with $G_N=C_o$ channels. A frequency-dependent learnable sigmoid $\varsigma$~\citep{learnablesigmoid2015} finally produces $\mathbf{M}\in(0,a)^{C_o\times T\times F}$ with bound $a>0$:
\begin{equation}
 \mathbf{M}=a\,\varsigma(\mathbf{D}^{(N)}).
\end{equation}
These coefficients are passed to the audio decoder together with the AC spectrum.

\subsection{Audio Decoder}
\label{sec:audio_decoder}

The audio decoder reconstructs the enhanced waveform from the coefficients and the AC spectrum. Its complex reconstruction operator $\mathcal{K}$~\citep{deepvqe2023} maps $\mathbf{X}_{\mathrm{ac}}$ and $\mathbf{M}$ to a compressed target-spectrum estimate $\widetilde{\mathbf{S}}_{\mathrm{tgt}}\in\mathbb{C}^{T\times F}$:
\begin{equation}
 \widetilde{\mathbf{S}}_{\mathrm{tgt}}=\mathcal{K}(\mathbf{X}_{\mathrm{ac}},\mathbf{M}).
\end{equation}
Magnitude compression $\mathcal{C}_p$ raises spectral magnitudes to a power $p\in(0,1)$ while preserving phase; its inverse recovers $\widehat{\mathbf{S}}_{\mathrm{tgt}}\in\mathbb{C}^{T\times F}$:
\begin{equation}
 \widehat{\mathbf{S}}_{\mathrm{tgt}}=|\widetilde{\mathbf{S}}_{\mathrm{tgt}}|^{1/p-1}\odot\widetilde{\mathbf{S}}_{\mathrm{tgt}}.
\end{equation}
Finally, iSTFT converts $\widehat{\mathbf{S}}_{\mathrm{tgt}}$ into $\widehat{\mathbf{s}}$.

\subsection{Joint Training Objective}
\label{sec:training_objective}

Joint training couples target-speech reconstruction with speaker discrimination: reconstruction losses supervise the estimated spectrum and waveform, while an auxiliary speaker loss encourages the BC embeddings to distinguish identities. The FSE extractor and backbone are optimized together so that the embeddings support target-speech recovery.

Let $\mathbf{S}_{\mathrm{tgt}}=\operatorname{STFT}(\mathbf{s})\in\mathbb{C}^{T\times F}$ denote the clean target spectrum. We constrain compressed magnitudes, complex spectral values, and time-domain samples using
\begin{align}
 \mathcal{L}_{\mathrm{mag}}&=\frac{1}{TF}\left\|\,|\mathcal{C}_p(\widehat{\mathbf{S}}_{\mathrm{tgt}})|-|\mathcal{C}_p(\mathbf{S}_{\mathrm{tgt}})|\,\right\|_F^2,\\
 \mathcal{L}_{\mathrm{RI}}&=\frac{1}{TF}\left\|\mathcal{C}_p(\widehat{\mathbf{S}}_{\mathrm{tgt}})-\mathcal{C}_p(\mathbf{S}_{\mathrm{tgt}})\right\|_F^2,\\
 \mathcal{L}_{\mathrm{wav}}&=\frac{1}{L}\|\widehat{\mathbf{s}}-\mathbf{s}\|_2^2,
\end{align}
where $\|\cdot\|_F$ and $\|\cdot\|_2$ are the Frobenius and Euclidean norms; the complex squared norm in $\mathcal{L}_{\mathrm{RI}}$ sums the real- and imaginary-part squared errors, giving phase-sensitive supervision alongside $\mathcal{L}_{\mathrm{mag}}$.

Speaker supervision is applied only to speech-active frames, so silent intervals do not bias identity learning. Let $\mathcal{V}\subseteq\{1,\ldots,T\}$ be the frames selected by voice activity detection on clean AC speech, $K$ the number of training speakers, $y$ the target class, and $\mathbf{w}_k\in\mathbb{R}^{D_e}$ the unit-norm weight for class $k$. With cosine similarity $c_{t,k}=\mathbf{e}_t^{\top}\mathbf{w}_k/\|\mathbf{e}_t\|_2\in[-1,1]$, margin $\mu>0$, scale $\tau>0$, and $\psi(c)=\cos(\arccos(c)+\mu)$, AAM-Softmax gives
\begin{equation}
 \mathcal{L}_{\mathrm{spk}}=-\frac{1}{|\mathcal{V}|}\sum_{t\in\mathcal{V}}
 \log\frac{\exp(\tau\psi(c_{t,y}))}
 {\exp(\tau\psi(c_{t,y}))+\sum_{k\ne y}\exp(\tau c_{t,k})}.
\end{equation}
With $\mathcal{L}_{\mathrm{rec}}=\mathcal{L}_{\mathrm{mag}}+\lambda_{\mathrm{RI}}\mathcal{L}_{\mathrm{RI}}+\mathcal{L}_{\mathrm{wav}}$ ($\lambda_{\mathrm{RI}}>0$), the joint objective is $\mathcal{L}=\mathcal{L}_{\mathrm{rec}}+\mathcal{L}_{\mathrm{spk}}$.
\section{Experimental Setup}
\label{sec:experiments}

\subsection{Datasets}

We constructed the training, validation, and test sets from synchronized AC and BC recordings in ABCS~\citep{wang2023abcs} and ESMB~\citep{wang2022sensorfusion}. We mixed the target AC recordings with environmental noise and competing speech and retained the corresponding BC recordings without added corruption. All waveforms were sampled at $16$~kHz, and training examples were cropped or zero-padded to $3$~s segments.

We partitioned the data by speaker in an $8:1:1$ ratio, with no speaker overlap across splits. The training, validation, and test sets contained $120$~h, $15$~h, and $15$~h of audio, respectively. The test set comprised $1,300$ mixtures across $13$ conditions with varying signal-to-noise ratios (SNRs) and signal-to-interference ratios (SIRs). FocusMe and all baselines were trained and evaluated on the same data splits. Appendix~\ref{app:datasets} provides details of the data sources and mixture construction.

\subsection{Implementation Details}
\label{sec:implementation}

\textbf{Model configuration.}
The audio encoder used a $32$~ms Hann window, $50\%$ overlap, and a $512$-point FFT for the STFT, with magnitude compression exponent $p=0.3$. CAFF used $C_s=2$ real--imaginary channels, $C_z=4$ augmented features, token width $D=16$, and $4$ attention heads. BC keys and values were pooled along frequency by a factor of $4$. Both residual branches used a dropout probability of $0.1$, and the spectral residual bound was $\eta=0.25$. Concatenating the AC, BC, and fused representations yielded $C_f=6$ input channels for the backbone.

The FSE extractor used $C_m=80$ Mel bins spanning $20$--$2000$~Hz, channel width $C_e=144$, and embedding width $D_e=192$. Its $N_e=4$ residual blocks used temporal kernel size $K_e=5$ and dilation rates $1$, $2$, $4$, and $8$, respectively. The backbone used $N=5$ stages in both the convolutional encoder and decoder. The encoder used $4\times3$ kernels with stride $(1,2)$ and channel widths $32$, $64$, $64$, $64$, and $128$. The F-GRU and T-GRU used $128$ and $512$ hidden units, respectively. The decoder channel widths were $64$, $64$, $64$, $32$, and $27$, and the coefficient output bound was $a=2$.

\textbf{Training configuration.}
We trained FocusMe for 150 epochs on eight NVIDIA RTX 4090 GPUs with an effective batch size of 32. Adam used an initial learning rate of $1\times 10^{-3}$ and zero weight decay. The learning rate was reduced by a factor of $0.9$ when the training objective averaged across GPUs plateaued, with a patience of three epochs. We jointly optimized the FSE extractor and reconstruction backbone using the objective in Section~\ref{sec:training_objective}, with $\lambda_{\mathrm{RI}}=0.2$, AAM-Softmax margin $\mu=0.2$, and scale $\tau=30$. We selected the checkpoint with the highest validation SI-SDR.

\subsection{Baselines and Evaluation Metrics}
\label{sec:evaluation}

\textbf{Baselines.}
We compared FocusMe with \revblue{seven baselines: the BC-only EBEN~\citep{hauret2023eben} and six} AC--BC \revblue{systems, namely} DBMIF~\citep{wu2026dbmif}, FCN~\citep{yu2019timedomain}, MMINet~\citep{wang2022mminet}, DCCRN~\citep{wang2022sensorfusion}, \revblue{VibVoice}~\citep{he2023vibvoice}\revblue{, and MBENet~\citep{zhang2025mbenet}}. Appendix~\ref{app:baselines} describes these models.

\textbf{Evaluation metrics.}
We evaluated waveform fidelity with SI-SDR~\citep{leroux2019sisdr}, perceptual quality with PESQ~\citep{rix2001pesq} and DNSMOS~\citep{reddy2021dnsmos}, and intelligibility with STOI~\citep{taal2011stoi} and ESTOI~\citep{jensen2016estoi}. We measured recognition accuracy using the CER of Whisper~\citep{whisper2023} transcriptions. For efficiency, we reported parameter counts (in millions) and multiply--accumulate operations (MACs, in billions), profiled using the \texttt{ptflops} package\footnote{\url{https://github.com/sovrasov/flops-counter.pytorch}}. Profiling used 1 s of \revblue{audio} at $16$~kHz\revblue{: BC alone for EBEN, and paired AC and BC for the other systems}. Table~\ref{tab:efficiency} also includes CPU and GPU inference time in milliseconds. Appendix~\ref{app:metrics} provides metric definitions, score aggregation, and timing settings.

\FloatBarrier
\section{Results}
\label{sec:results}

\subsection{Comparison with State-of-the-Art Models}
\label{sec:results_overall}

\revblue{Table~\ref{tab:model_details} summarizes the input modalities, processing domains, and causality of the models.}

\begin{table}[!htb]
  \centering
  \caption{\revblue{Details of compared models.}}
  \label{tab:model_details}
  \small
  \setlength{\tabcolsep}{4pt}
  \renewcommand{\arraystretch}{1.12}
  \begin{tabular*}{\textwidth}{@{\extracolsep{\fill}}llll@{}}
    \toprule
    \revblue{Model} & \revblue{Modality} & \revblue{Domain} & \revblue{Causal} \\
    \midrule
    \revblue{EBEN~\citep{hauret2023eben}} & \revblue{BC-only} & \revblue{Time} & \revblue{No} \\
    \revblue{FCN~\citep{yu2019timedomain}} & \revblue{AC+BC} & \revblue{Time} & \revblue{Yes} \\
    \revblue{DCCRN~\citep{wang2022sensorfusion}} & \revblue{AC+BC} & \revblue{Time--Frequency} & \revblue{Yes} \\
    \revblue{MMINet~\citep{wang2022mminet}} & \revblue{AC+BC} & \revblue{Time} & \revblue{Yes} \\
    \revblue{VibVoice~\citep{he2023vibvoice}} & \revblue{AC+BC} & \revblue{Time--Frequency} & \revblue{Yes} \\
    \revblue{MBENet~\citep{zhang2025mbenet}} & \revblue{AC+BC} & \revblue{Time--Frequency} & \revblue{Yes} \\
    \revblue{DBMIF~\citep{wu2026dbmif}} & \revblue{AC+BC} & \revblue{Time} & \revblue{No} \\
    \midrule
    \revblue{\textbf{FocusMe (ours)}} & \revblue{AC+BC} & \revblue{Time--Frequency} & \revblue{Yes} \\
    \bottomrule
  \end{tabular*}
\end{table}

\revblue{\textbf{Average performance.}}
Table~\ref{tab:mean_performance} reports the mean scores across $13$ equally weighted test conditions. FocusMe \revblue{achieved the best mean} PESQ\revblue{, STOI,} ESTOI\revblue{,} and \revblue{CER, and tied MBENet for the highest DNSMOS at the reported precision}. Compared with DCCRN\revblue{,} FocusMe increased PESQ from $2.29$ to $2.48$ and reduced CER from $22.85\%$ to $17.03\%$.

\begin{table}[!htb]
  \centering
  \caption{\revblue{Mean performance} across $13$ \revblue{equally weighted} test conditions with environmental noise and competing speech. \revblue{Bold} and underlined values \revblue{mark} the best and second-best \revblue{distinct values}, respectively; \revblue{ties share highlighting. Arrows} indicate \revblue{the} preferred \revblue{direction}.}
  \label{tab:mean_performance}
  \small
  \setlength{\tabcolsep}{4pt}
  \renewcommand{\arraystretch}{1.08}
  \begin{tabular*}{\textwidth}{@{\extracolsep{\fill}}lcccccc@{}}
    \toprule
    Model & {SI-SDR(dB)$\,\uparrow$} & PESQ$\,\uparrow$ & STOI$\,\uparrow$ & ESTOI$\,\uparrow$ & DNSMOS$\,\uparrow$ & {CER(\%)$\,\downarrow$} \\
    \midrule
    \revblue{EBEN~\citep{hauret2023eben}} & \revblue{-0.17} & \revblue{1.34} & \revblue{0.69} & \revblue{0.54} & \revblue{2.89} & \revblue{81.04} \\
    FCN~\citep{yu2019timedomain} & 4.78 & 1.26 & 0.69 & 0.52 & 2.50 & 50.69 \\
    DCCRN~\citep{wang2022sensorfusion} & 9.74 & \underline{2.29} & \underline{0.86} & \underline{0.78} & \underline{3.11} & {22.85} \\
    MMINet~\citep{wang2022mminet} & {\underline{11.44}} & 1.76 & 0.83 & 0.73 & 2.81 & 29.22 \\
    VibVoice~\citep{he2023vibvoice} & 8.40 & 1.96 & 0.82 & 0.73 & 2.95 & 34.59 \\
    \revblue{MBENet~\citep{zhang2025mbenet}} & \revblue{\textbf{12.60}} & \revblue{2.22} & \revblue{0.85} & \revblue{0.77} & \revblue{\textbf{3.17}} & \revblue{\underline{21.65}} \\
    DBMIF~\citep{wu2026dbmif} & 7.57 & 1.59 & 0.79 & 0.69 & 2.64 & 36.82 \\
    \midrule
    \textbf{FocusMe} & {11.27} & \textbf{2.48} & \textbf{0.88} & \textbf{0.81} & \textbf{3.17} & \textbf{17.03} \\
    \bottomrule
  \end{tabular*}
\end{table}

\revblue{\textbf{Challenging conditions.}}
At SNR $-15$~dB and SIR $-10$~dB, where both environmental noise and competing speech exceeded the target in power, FocusMe \revblue{led} on \revblue{PESQ, STOI, ESTOI, and CER}. Its CER advantage over \revblue{MBENet} widened from \revblue{$4.62$} percentage points on average to \revblue{$10.96$} percentage points in this condition (Table~\ref{tab:extreme_performance}). Appendix~\ref{app:detailed_results} reports the per-condition results for all eight systems across the SNR and SIR sweeps.

\begin{table}[!htb]
  \centering
  \caption{Target-speech recovery under joint environmental noise and competing speech at SNR $-15$~dB and SIR $-10$~dB.}
  \label{tab:extreme_performance}
  \small
  \setlength{\tabcolsep}{4pt}
  \renewcommand{\arraystretch}{1.08}
  \begin{tabular*}{\textwidth}{@{\extracolsep{\fill}}lcccccc@{}}
    \toprule
    Model & {SI-SDR(dB)$\,\uparrow$} & PESQ$\,\uparrow$ & STOI$\,\uparrow$ & ESTOI$\,\uparrow$ & DNSMOS$\,\uparrow$ & {CER(\%)$\,\downarrow$} \\
    \midrule
    \revblue{EBEN~\citep{hauret2023eben}} & \revblue{0.04} & \revblue{1.35} & \revblue{0.70} & \revblue{0.55} & \revblue{\textbf{2.92}} & \revblue{81.01} \\
    FCN~\citep{yu2019timedomain} & -4.90 & 1.07 & 0.52 & 0.27 & 2.26 & 103.55 \\
    DCCRN~\citep{wang2022sensorfusion} & -0.74 & {1.51} & \underline{0.72} & \underline{0.59} & 2.52 & {62.21} \\
    MMINet~\citep{wang2022mminet} & \textbf{4.63} & 1.35 & 0.71 & 0.56 & {2.58} & 81.09 \\
    VibVoice~\citep{he2023vibvoice} & -2.71 & 1.32 & 0.64 & 0.50 & 2.44 & 95.92 \\
    \revblue{MBENet~\citep{zhang2025mbenet}} & \revblue{\underline{4.34}} & \revblue{\underline{1.58}} & \revblue{0.69} & \revblue{0.57} & \revblue{2.61} & \revblue{\underline{56.46}} \\
    DBMIF~\citep{wu2026dbmif} & -3.04 & 1.14 & 0.59 & 0.44 & 2.30 & 90.32 \\
    \midrule
    \textbf{FocusMe} & {1.30} & \textbf{1.59} & \textbf{0.76} & \textbf{0.64} & {\underline{2.63}} & \textbf{45.50} \\
    \bottomrule
  \end{tabular*}
\end{table}

\revblue{\textbf{Qualitative comparison.}}
The spectrograms in Appendix~\ref{app:spectrograms} show that FocusMe preserves target-aligned harmonic bands and higher-frequency speech structure while suppressing diffuse residual energy from competing speech at SNR $10$~dB and SIR $-10$~dB (Figure~\ref{fig:spectrogram_speech}) and environmental noise at SNR $-15$~dB and SIR $10$~dB (Figure~\ref{fig:spectrogram_noise}). In addition, we have generated audio enhanced using different methods, and sample audio is available for listening\footnote{\url{https://focusme-paper.github.io/FocusMe/}}. From a listening perspective, FocusMe exhibits less distortion and fewer instances of noise leakage.

\subsection{\revblue{Computational Efficiency}}
\label{sec:results_efficiency}

\begin{table}[!htb]
  \centering
  \caption{Model complexity and \revblue{model} inference time for the compared systems. Parameter counts are in millions and MACs in billions; CPU and GPU \revblue{times are} in milliseconds. \revblue{Bold and underlined values mark the lowest and second-lowest values in each column, respectively.}}
  \label{tab:efficiency}
  \small
  \setlength{\tabcolsep}{4pt}
  \renewcommand{\arraystretch}{1.08}
  \begin{tabular*}{\textwidth}{@{\extracolsep{\fill}}lrrrr@{}}
    \toprule
    Model & \revblue{Params.(M)$\,\downarrow$} & \revblue{MACs(G)$\,\downarrow$} & \revblue{CPU(ms)$\,\downarrow$} & \revblue{GPU(ms)$\,\downarrow$} \\
    \midrule
    \revblue{EBEN~\citep{hauret2023eben}} & \revblue{\underline{1.95}} & \revblue{\textbf{0.75}} & \revblue{\textbf{80.150\,$\pm$\,1.741}} & \revblue{\underline{3.883\,$\pm$\,0.105}} \\
    FCN~\citep{yu2019timedomain} & \textbf{0.30} & 4.84 & 453.929\,$\pm$\,5.261 & \textbf{1.586\,$\pm$\,0.005} \\
    DCCRN~\citep{wang2022sensorfusion} & 4.91 & 1.64 & {287.397\,$\pm$\,2.675} & {93.617\,$\pm$\,0.077} \\
    MMINet~\citep{wang2022mminet} & 3.70 & 7.42 & {1117.096\,$\pm$\,33.351} & {9.043\,$\pm$\,0.021} \\
    VibVoice~\citep{he2023vibvoice} & {3.10} & 3.15 & {277.369\,$\pm$\,3.087} & {6.977\,$\pm$\,0.108} \\
    \revblue{MBENet~\citep{zhang2025mbenet}} & \revblue{3.85} & \revblue{5.67} & \revblue{638.714\,$\pm$\,23.619} & \revblue{11.105\,$\pm$\,0.132} \\
    DBMIF~\citep{wu2026dbmif} & 10.41 & {\underline{1.49}} & {404.126\,$\pm$\,2.470} & {92.259\,$\pm$\,0.201} \\
    \midrule
    \textbf{FocusMe} & 4.30 & {1.50} & {\underline{250.479\,$\pm$\,3.802}} & {6.739\,$\pm$\,0.019} \\
    \bottomrule
  \end{tabular*}
\end{table}

As shown in Table~\ref{tab:efficiency}, FocusMe used $12.42\%$ fewer parameters and $8.54\%$ fewer MACs than DCCRN while improving perceptual quality, intelligibility, and recognition accuracy (Table~\ref{tab:mean_performance}). FocusMe had the \revblue{second-lowest} mean CPU inference time ($250.479$~ms)\revblue{, behind the BC-only EBEN ($80.150$~ms),} and the \revblue{third-lowest} mean GPU inference time ($6.739$~ms), behind FCN ($1.586$~ms) \revblue{and EBEN ($3.883$~ms)}. \revblue{Among AC--BC systems}, FocusMe \revblue{had the lowest CPU and second-lowest GPU inference times. Compared} with \revblue{MBENet, FocusMe used more parameters ($4.30$ vs.\ $3.85$~M) but fewer MACs ($1.50$ vs.\ $5.67$~G) and achieved} lower \revblue{CPU} and \revblue{GPU} inference \revblue{times}.

\FloatBarrier
\subsection{\revblue{Ablation Study}}
\label{sec:results_ablation}

We ablate adaptive AC--BC fusion and BC-derived speaker cues at SNR $-15$~dB and SIR $-10$~dB, where environmental noise and competing speech are both strong (Table~\ref{tab:ablation_results}).

\begin{table}[!htbp]
  \centering
  \caption{Ablation study of acoustic fusion and BC speaker conditioning at SNR $-15$~dB and SIR $-10$~dB. Here w/o and w/ mean without and with; CAFF denotes cross-attention feature fusion; add and concat denote elementwise addition and channel-wise concatenation; AFF denotes the attention-fused feature of \citet{wang2022sensorfusion}; FSE denotes frame-level speaker embedding; spk. loss denotes the speaker classification loss; and $N_e$ is the number of FSE extractor residual blocks. Bold marks the best value within each ablation group and underlining the second-best.}
  \label{tab:ablation_results}
  \small
  \setlength{\tabcolsep}{3pt}
  \renewcommand{\arraystretch}{1.12}
  \resizebox{\textwidth}{!}{%
    \begin{tabular}{@{}lcccccccc@{}}
      \toprule
      Variant & Params.~(M)$\,\downarrow$ & MACs~(G)$\,\downarrow$ & SI-SDR~(dB)$\,\uparrow$ & PESQ$\,\uparrow$ & STOI$\,\uparrow$ & ESTOI$\,\uparrow$ & DNSMOS$\,\uparrow$ & CER~(\%)$\,\downarrow$ \\
      \midrule
      w/o CAFF & 4.29 & \textbf{1.39} & 0.47 & 1.47 & 0.71 & 0.57 & 2.52 & 65.15 \\
      w/ add & 4.29 & \textbf{1.39} & 0.45 & 1.38 & 0.68 & 0.55 & 2.55 & 72.68 \\
      w/ concat & 4.29 & 1.39 & 0.77 & 1.48 & 0.72 & 0.59 & 2.54 & 52.38 \\
      w/ AFF & 4.30 & 1.50 & 0.77 & 1.50 & 0.73 & 0.60 & 2.55 & \underline{48.83} \\
      w/o FSE & \textbf{3.71} & \underline{1.47} & 0.86 & 1.51 & 0.72 & 0.59 & 2.54 & 62.08 \\
      w/o spk. loss & 4.30 & 1.50 & \underline{0.98} & \underline{1.54} & \underline{0.74} & \underline{0.61} & \underline{2.55} & 51.33 \\
      \midrule
      \textbf{FocusMe ($N_e=4$)} & 4.30 & 1.50 & \textbf{1.30} & \textbf{1.59} & \textbf{0.76} & \textbf{0.64} & \textbf{2.63} & \textbf{45.50} \\
      FocusMe ($N_e=3$) & 4.24 & 1.50 & 0.96 & 1.53 & 0.74 & 0.61 & 2.55 & 54.88 \\
      FocusMe ($N_e=2$) & \underline{4.17} & 1.50 & 0.91 & 1.52 & 0.73 & 0.60 & 2.53 & 57.76 \\
      \bottomrule
    \end{tabular}%
  }
\end{table}

\textbf{Acoustic fusion.}
We compared CAFF with four alternatives: no fusion, elementwise addition of AC and BC features, channel-wise concatenation, and AFF~\citep{wang2022sensorfusion}. Removing fusion reduced SI-SDR from $1.30$ to $0.47$~dB and increased CER from $45.50\%$ to $65.15\%$, and direct addition degraded both further ($0.45$~dB, $72.68\%$), showing that simple combination did not provide effective fusion under this condition. Channel-wise concatenation improved all six metrics over removing fusion ($0.77$~dB, $52.38\%$), and AFF reached the same SI-SDR with a lower CER of $48.83\%$ despite matching the full model's parameter and MAC counts at the reported precision. CAFF nevertheless achieved the best results across all six metrics, supporting its effectiveness in combining the paired AC and BC features.

\textbf{Speaker conditioning.}
Removing the FSE extractor reduced SI-SDR to $0.86$~dB and increased CER to $62.08\%$; omitting the speaker classification loss while retaining the extractor raised CER to $51.33\%$ and degraded all six metrics. This distinction supports both the contribution of the BC conditioning branch and the value of explicit speaker supervision for learning its representations.

\textbf{Extractor depth.}
Reducing $N_e$ from 4 to 3 and 2 lowered the parameter count from $4.30$ to $4.24$ and $4.17$~M, with MAC counts unchanged at $1.50$~G at the reported precision, but SI-SDR decreased from $1.30$ to $0.96$ and $0.91$~dB, and CER increased from $45.50\%$ to $54.88\%$ and $57.76\%$. Among the tested depths, four blocks thus gave the highest SI-SDR and the lowest CER at a modest parameter cost.

\FloatBarrier
\subsection{\revblue{Speaker Representation Analysis}}
\label{sec:results_representation}

\revblue{We examined whether the FSE extractor encodes speaker-discriminative information for speakers excluded from training. Complementing the enhancement ablations in Section~\ref{sec:results_ablation}, this analysis tests whether frame-level BC embeddings group by speaker identity without using speaker labels to form the groups.}

\begin{figure}[!htbp]
  \centering
  \includegraphics[width=\textwidth]{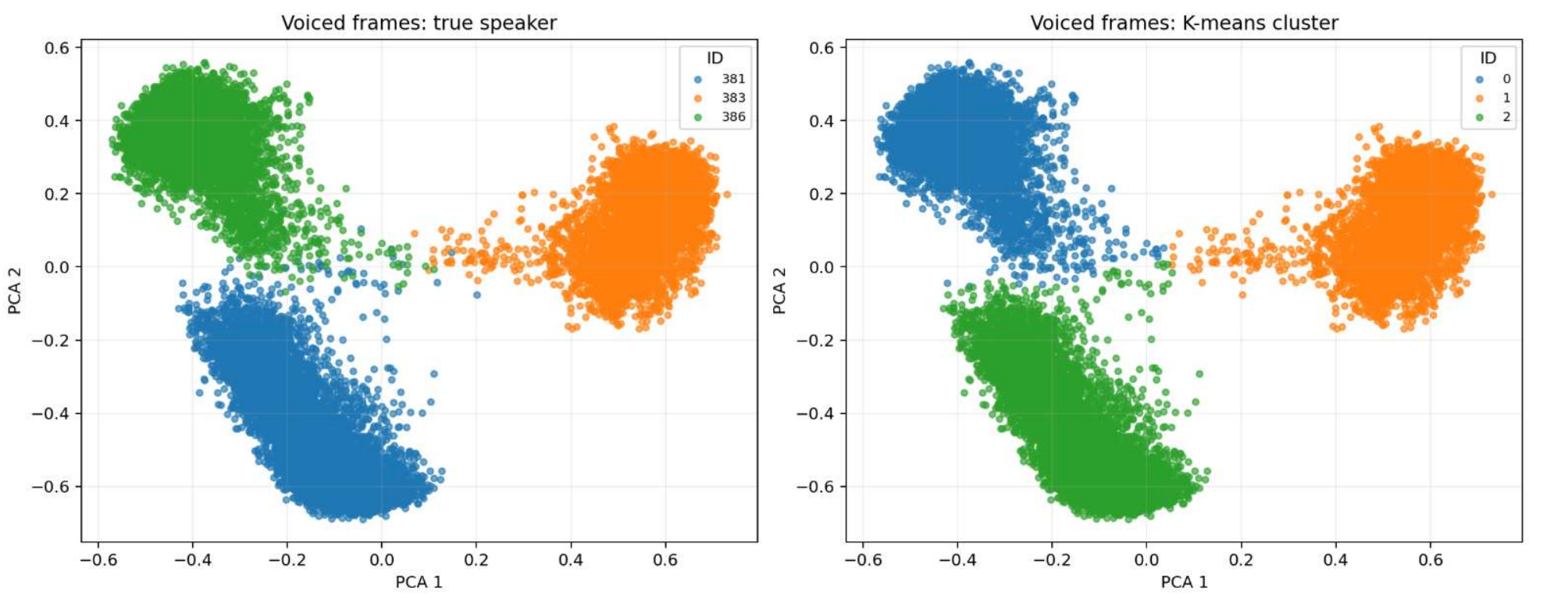}
  \caption{\revblue{Frame-level} BC \revblue{embeddings} from three \revblue{speakers excluded from training ($100$ utterances each), projected into two dimensions by PCA}. \revblue{Each point represents a valid speech frame. The same points} are colored by ground-truth speaker identity (left) and \revblue{by} $K$-means assignments \revblue{computed in the two-dimensional PCA space} with $K=3$ (right). \revblue{Colors are assigned independently in the two panels.}}
  \label{fig:clustering_analysis}
\end{figure}

\revblue{We selected three unseen speakers with $100$ utterances each and used the trained FSE extractor to obtain $192$-dimensional embeddings from their BC recordings. We retained embeddings from valid speech frames and jointly projected them into two dimensions using principal component analysis (PCA). We then applied unsupervised $K$-means clustering to the resulting two-dimensional coordinates, setting $K=3$ to match the number of speakers. Speaker labels were used only to interpret the resulting groups. Figure~\ref{fig:clustering_analysis} displays the same projected points in both panels, colored by ground-truth speaker identity on the left and by cluster assignment on the right. Each point represents one speech frame.}

\revblue{In the PCA projection, frames from the same speaker formed largely distinct groups, and the $K$-means assignments broadly matched these groups, with some overlap near their boundaries. This correspondence provides qualitative evidence that the frame-level BC embeddings retain speaker-discriminative information for these three unseen speakers, consistent with their intended role as speaker cues for the reconstruction backbone.}

\FloatBarrier



\section{Conclusion}
\label{sec:conclusion}

We presented FocusMe, a causal speech enhancement framework that uses synchronized BC speech as both complementary acoustic evidence and an enrollment-free speaker cue. Adaptive cross-attention fusion combines AC and BC features, while frame-level BC representations learned with speaker supervision condition target-speech reconstruction. On speaker-disjoint mixtures constructed from ABCS and ESMB, FocusMe achieved the best average perceptual quality, intelligibility, and recognition accuracy among the evaluated systems. Ablations under severe interference showed that acoustic fusion and BC conditioning each contribute to performance, with further gains from explicit speaker supervision. These findings support jointly exploiting the acoustic and speaker-discriminative information in BC speech for target-speech recovery under strong noise and competing speech.

\textbf{Limitations.}
Our \revblue{controlled benchmark} used synthetic AC mixtures with synchronized BC recordings and no added BC corruption\revblue{. Appendix~\ref{app:real_world} supplements this benchmark with a subway recording and tests under different motion and wearing conditions}. The respective contributions of speaker identity and synchronized phonetic content in the BC representations remain unresolved. Future work will investigate this distinction and \revblue{systematically} evaluate robustness to BC noise, temporal misalignment, contact variation, and device changes, alongside end-to-end streaming latency in real recording conditions.

\subsection*{AI use statement}

We used generative AI tools for language editing, terminology checks, and LaTeX formatting of the manuscript. The research method, experiments, and reported results were supplied by the authors, who take responsibility for the final text and scientific claims.

\subsection*{Ethics statement}

\revblue{The benchmark experiments use previously released speech and noise corpora. We additionally collected paired AC and BC recordings with a wearable headset for the supplementary real-world evaluation in Appendix~\ref{app:real_world}. The paired recordings contain speaker information, and the data-collection snapshot obscures the wearer's face. Access information for the benchmark corpora is provided in the original dataset releases.}

\subsection*{Reproducibility statement}

Section~\ref{sec:method} describes the model architecture and training objective, while Section~\ref{sec:experiments} details the implementation and evaluation settings. Appendix~\ref{app:datasets} documents the source corpora, speaker partitions, and mixture construction. Appendices~\ref{app:baselines} and~\ref{app:metrics} describe the baseline configurations and evaluation metrics, respectively. Detailed results for the SNR and SIR sweeps are provided in Appendix~\ref{app:detailed_results}, and the results under the joint interference condition are reported in Table~\ref{tab:extreme_performance}. \revblue{Appendix~\ref{app:real_world} describes the supplementary real-world recording setup and evaluation under different motion and wearing conditions.} We will make the code and pre-trained models publicly available in the future.

\bibliography{references}
\bibliographystyle{iclr2027_conference}

\appendix
\section{Datasets and Mixture Construction}
\label{app:datasets}

\textbf{Source corpora.}
The Air- and Bone-Conducted synchronized Speech (ABCS) corpus~\citep{wang2023abcs}\footnote{ABCS corpus: \url{https://github.com/wangmou21/abcs}.} contains $47{,}182$ paired AC and BC utterances from $100$ speakers, totaling approximately $42$~h. Participants wore a headset and read text prompts in an anechoic chamber. Each speaker contributed approximately $25$~min of speech, and individual utterances lasted $1$--$5$~s. The synchronized recordings provide two observations of the same utterance, allowing the AC recording to serve as the reconstruction reference and the BC recording as the auxiliary input.

The Elevoc Simultaneously-recorded Microphone/Bone-sensor (ESMB) corpus~\citep{wang2022sensorfusion}\footnote{ESMB corpus: \url{https://github.com/elevoctech/ESMB-corpus}.} contains $128$~h of Chinese read speech from $287$ speakers ($131$ male and $156$ female). Speech was captured with a pair of Elevoc Clear earbuds. Each earbud included an ST25ba BC sensor near the ear canal to capture articulation-induced vibrations and an external AC sensor operating as a close-talk microphone. Participants read Chinese prompts for approximately $20$~min each. The released recordings were sampled at $16$~kHz, with stereo channels corresponding to the two earbuds. In our experiments, the target speech and its BC conditioning signal were taken from the same synchronized recording.

\textbf{Noise and interfering-speech sources.}
Environmental noise for training and validation was drawn from the DNS Challenge~\citep{reddy2020dns} and DEMAND~\citep{thiemann2013demand}, with disjoint noise-file sets used for the two splits. Evaluation noise was drawn from QUT-NOISE~\citep{qut2010}. Competing speech was drawn from AISHELL-1~\citep{bu2017aishell} and VCTK~\citep{veaux2019vctk}, providing Mandarin and English interference, respectively, with no overlap in interfering-speaker identities across the training, validation, and evaluation splits. Within each split, the available noise files were pooled across noise datasets, and the available interfering-speech files were pooled across speech datasets. Files were sampled uniformly from each pool. These recordings supplied the additive interference in the AC mixtures, and the paired ABCS and ESMB recordings supplied the target speaker.

\textbf{Speaker partitions.}
We pooled the target speakers from ABCS and ESMB and randomly partitioned them into training, validation, and test sets using a random seed of 2666. The resulting splits contained 310, 38, and 38 speakers, respectively, corresponding to an approximately $8:1:1$ ratio. All utterances and both recording modalities associated with each target speaker were assigned to the same split, ensuring that no target speaker appeared in more than one split. FocusMe and all baselines used these same partitions.

\textbf{Waveform preparation.}
All waveforms were processed at $16$~kHz. Training examples consisted of $3$~s segments, corresponding to $48{,}000$ samples. Paired AC and BC recordings were required to have equal lengths after loading and were subjected to identical cropping and padding operations. For utterances longer than $3$~s, a contiguous segment was extracted with its starting sample selected uniformly from all valid positions. Utterances shorter than $3$~s were zero-padded to the required length, with the left-padding length selected uniformly from zero to the total padding length and the remaining padding applied on the right. Utterances of exactly $3$~s were retained unchanged. Noise and interfering-speech recordings were independently cropped or zero-padded using the same length-adjustment procedure. No additional intermodal delay estimation or compensation was performed by the data loader. During validation and inference, each supplied audio file was loaded at its full duration without additional cropping.

\textbf{Mixture construction and level calibration.}
For an example containing $L$ audio samples, let $\mathbf{s},\mathbf{x}_{\mathrm{bc}},\mathbf{n}_0,\mathbf{i}_0\in\mathbb{R}^{L}$ denote the clean AC target, its synchronized BC recording, an unscaled noise segment, and unscaled competing speech, respectively. The AC mixture $\mathbf{x}_{\mathrm{ac}}\in\mathbb{R}^{L}$ is expressed as
\begin{equation}
 \mathbf{x}_{\mathrm{ac}}=\mathbf{s}+\alpha_n\mathbf{n}_0+\alpha_i\mathbf{i}_0,
 \label{eq:data_mixture}
\end{equation}
where $\alpha_n,\alpha_i\in\mathbb{R}_{>0}$ control the noise and interference levels. Let $\mathcal{P}:\mathbb{R}^{L}\rightarrow\mathbb{R}_{\geq0}$ denote the signal-power estimator, and let $\rho_n,\rho_i\in\mathbb{R}$ denote the desired SNR and SIR in decibels. For nonzero source powers, the corresponding amplitude gains are
\begin{equation}
 \alpha_n=\sqrt{\frac{\mathcal{P}(\mathbf{s})}{\mathcal{P}(\mathbf{n}_0)}}\,10^{-\rho_n/20},
 \qquad
 \alpha_i=\sqrt{\frac{\mathcal{P}(\mathbf{s})}{\mathcal{P}(\mathbf{i}_0)}}\,10^{-\rho_i/20}.
 \label{eq:data_gains}
\end{equation}
Both ratios are defined relative to the clean target speech. \revblue{FocusMe and the AC--BC baselines, including MBENet,} received the pair $(\mathbf{x}_{\mathrm{ac}},\mathbf{x}_{\mathrm{bc}})$\revblue{; the BC-only EBEN received only $\mathbf{x}_{\mathrm{bc}}$. All models were} trained to reconstruct \revblue{the clean AC target} $\mathbf{s}$. No environmental noise or competing speech was added to the BC recording.

The data-generation ranges were $-15$ to $20$~dB for SNR and $-10$ to $20$~dB for SIR. Signal power was estimated as the mean squared amplitude over the entire segment, including silent and zero-padded samples, without voice-activity-based exclusion. Before mixing, the target speech, noise, and interfering speech were peak-normalized and adjusted to a common RMS level. Noise and interfering speech were then scaled separately relative to the target speech to obtain the sampled SNR and SIR, respectively. SNR and SIR values were drawn independently and uniformly from their respective configured candidate lists.

For each training example, one noise file and one interfering-speech file were sampled uniformly from their respective file lists. Each selected recording was independently adjusted to the training-segment length: longer recordings were cropped using a uniformly sampled valid starting position, whereas shorter recordings were zero-padded with a uniformly sampled left-padding length. The resulting signals were added over the same segment, with their active overlap determined by the sampled crops and padding positions.

After mixing, the mixture RMS level was randomly selected in integer-dB steps from $L_0-10$ to $L_0+9$~dBFS, where $L_0$ denotes the configured nominal RMS level. The resulting gain was also applied to the AC target. If the mixture peak exceeded $0.999$, both the mixture and the AC target were scaled down by a common factor to place the mixture peak just below $0.99$. Training mixtures were generated online during data loading.

\textbf{Test conditions and shared evaluation.}
The test set comprised $1,300$ mixtures across the $13$ SNR--SIR combinations in Table~\ref{tab:data_test_conditions}, with $100$ mixtures per combination. Six conditions varied environmental noise at a fixed SIR, and six varied competing speech at a fixed SNR. The final condition combined the lowest SNR and SIR. \revblue{For each condition, the AC--BC speech pairs were randomly sampled from a held-out test set with no overlap with the training data. The selected pairs could differ across conditions. Within each condition, all systems shared the same underlying speech samples and clean AC references, with each system receiving its required input modalities; EBEN used only the corresponding BC recordings.}

\begin{table}[htbp]
 \centering
 \caption{Test configuration for evaluating robustness to environmental noise and competing speech. The $13$ SNR--SIR pairs comprised six noise conditions, six competing-speech conditions, and one joint condition. Each pair contained $100$ mixtures, yielding $1{,}300$ test mixtures shared by all models.}
 \label{tab:data_test_conditions}
 \small
 \begin{tabular}{@{}lccr@{}}
  \toprule
  Condition group & SNR (dB) & SIR (dB) & Mixtures \\
  \midrule
  Environmental noise & $\{-15,-10,-5,0,5,15\}$ & $10$ & $600$ \\
  Competing speech & $10$ & $\{-10,-5,0,5,10,15\}$ & $600$ \\
  Joint interference & $-15$ & $-10$ & $100$ \\
  \bottomrule
 \end{tabular}
\end{table}

\section{Baseline Models}
\label{app:baselines}

\revblue{We compared FocusMe with seven baselines: the BC-only EBEN and six AC--BC systems (DBMIF, FCN, MMINet, DCCRN, VibVoice, and MBENet). We followed the model architectures reported in the original papers and retrained all baselines on the data splits in Appendix~\ref{app:datasets}, using a common optimizer, learning rate, and number of training epochs. EBEN evaluates reconstruction from the BC signal alone, while the AC--BC baselines also exploit the noisy AC observation.}

\revblue{\textbf{EBEN.}}
\revblue{The Extreme Bandwidth Extension Network (EBEN)~\citep{hauret2023eben}\footnote{Code: \url{https://github.com/jhauret/eben}.} reconstructs wideband speech from a body-conduction waveform alone. A pseudo-quadrature mirror filter bank decomposes the input into subbands, and a U-Net-like generator predicts enhanced subband signals before waveform synthesis. Training combines adversarial and discriminator feature-matching losses, with discriminators operating on the upper subbands and the full-band waveform. In our comparison, EBEN receives only the BC recording and serves as a bandwidth-extension baseline without access to the noisy AC mixture.}

\textbf{DBMIF.}
The Deep Balanced Multimodal Iterative Fusion framework~\citep{wu2026dbmif}\footnote{Code: \url{https://github.com/wyl516w/dbmif}.} enhances speech through separate AC and BC branches and a central fusion branch. A filter bank first decomposes the input waveforms into subbands, which are processed by a multiscale encoder--decoder. Iterative attention combines the modality features, while cross-branch gates allow the fusion stream and the two sensor streams to modulate one another. A balanced-interaction bottleneck further refines the joint representation. The estimated subbands are then synthesized into the enhanced waveform.

\textbf{FCN.}
The fully convolutional network~\citep{yu2019timedomain}\footnote{Code: \url{https://github.com/WilliamYu1993/BAMSE}.} maps paired AC and BC waveforms to clean AC speech in the time domain. Its early-fusion variant concatenates the two waveforms at the input and processes them with a shared convolutional network. The late-fusion variant first performs AC enhancement and BC-to-AC conversion in separate networks, then concatenates their outputs and applies an additional convolutional fusion network. The variants therefore differ in whether sensor information is combined before or after modality-specific reconstruction. We used the early fusion configuration.

\textbf{MMINet.}
MMINet~\citep{wang2022mminet} uses synchronized AC and BC speech in an end-to-end encoder--decoder architecture. The encoder converts the waveforms into a learned representation, and an involution network uses information from both modalities to estimate a mask for the clean speech component. Applying this mask suppresses unwanted components in the encoded features. The decoder then maps the masked representation back to an enhanced AC waveform.

\textbf{DCCRN.}
DCCRN denotes the AC-BC sensor-fusion system of \citet{wang2022sensorfusion} in our comparison. The system operates on complex spectra and extracts features from the two sensors before fusion. Its attention module combines local and global channel context to determine the contributions of AC and BC features. The fused representation is mapped to the real and imaginary components of the clean AC spectrum, allowing the reconstructed speech to use an estimated phase as well as an estimated magnitude.

\textbf{VibVoice.}
VibVoice~\citep{he2023vibvoice}\footnote{Code: \url{https://github.com/CUHK-AIoT-Sensing/vibvoice}.} combines microphone audio with bone-conducted vibrations captured on head-mounted wearables. Separate encoders extract features from the audio and vibration spectrograms. A fusion decoder combines these features and predicts a magnitude mask for the noisy audio spectrum. During training, an auxiliary decoder predicts the low-frequency clean speech spectrum from the vibration features alone, providing supervision for the vibration branch. The masked audio spectrum is used for waveform reconstruction.

\revblue{\textbf{MBENet.}}
\revblue{MBENet~\citep{zhang2025mbenet} combines BC and AC signals for target-speaker extraction. It uses the target speaker's BC recording together with the AC mixture to recover the desired speech. The configuration evaluated here is a causal time--frequency model, as summarized in Table~\ref{tab:model_details}. MBENet provides a comparison with an AC--BC fusion approach designed specifically for target-speaker extraction.}

\section{Evaluation Metrics}
\label{app:metrics}

Let $\mathbf{s},\widehat{\mathbf{s}}\in\mathbb{R}^{L}$ denote the clean target and enhanced waveforms, respectively, where $L$ is the number of audio samples. We evaluated waveform fidelity, perceptual quality, intelligibility, and recognition accuracy using the metrics below.

\textbf{SI-SDR.}
Scale-invariant signal-to-distortion ratio~\citep{leroux2019sisdr} evaluates waveform reconstruction after compensating for a global gain difference. With the optimal projection gain $\alpha_\star\in\mathbb{R}$, the score is
\begin{equation}
 \alpha_\star=\frac{\widehat{\mathbf{s}}^{\top}\mathbf{s}}{\|\mathbf{s}\|_2^2},
 \qquad
 \mathrm{SI\!-\!SDR}
 =10\log_{10}\frac{\|\alpha_\star\mathbf{s}\|_2^2}
 {\|\widehat{\mathbf{s}}-\alpha_\star\mathbf{s}\|_2^2}.
 \label{eq:metric_sisdr}
\end{equation}
The numerator and denominator measure projected target energy and residual error energy. Higher SI-SDR (in decibels) indicates better waveform fidelity.

\textbf{PESQ.}
Perceptual evaluation of speech quality~\citep{rix2001pesq} estimates perceived quality from the enhanced signal and a clean reference. The algorithm aligns the signals, transforms them into auditory representations, and aggregates perceptual disturbances across time and frequency. Its symmetric and asymmetric disturbance terms account for differences in the perceptual effects of signal distortion. Higher scores indicate better predicted quality. We used the Python \texttt{pesq} package in wideband mode (ITU-T P.862.2) at a sampling rate of $16$~kHz.

\textbf{STOI.}
Short-time objective intelligibility~\citep{taal2011stoi} compares temporal envelopes in one-third-octave bands after removing silent intervals. Let $J,Q,U\in\mathbb{N}_{>0}$ denote the number of bands, the segment length in frames, and the number of segments, respectively. For band $j\in\{1,\ldots,J\}$ and segment $m\in\{1,\ldots,U\}$, the reference and enhanced envelopes are $\mathbf{a}_{j,m},\mathbf{b}_{j,m}\in\mathbb{R}_{+}^{Q}$. With a clipping threshold $\beta\in\mathbb{R}$ in decibels, the enhanced envelope is normalized and clipped to give $\widetilde{\mathbf{b}}_{j,m}\in\mathbb{R}^{Q}$:
\begin{equation}
 \widetilde{\mathbf{b}}_{j,m}
 =\min\left(
 \frac{\|\mathbf{a}_{j,m}\|_2}{\|\mathbf{b}_{j,m}\|_2}\mathbf{b}_{j,m},
 (1+10^{-\beta/20})\mathbf{a}_{j,m}
 \right),
 \label{eq:metric_stoi_clip}
\end{equation}
where the minimum is taken elementwise. Let $\mathbf{a}^{\circ}_{j,m},\mathbf{b}^{\circ}_{j,m}\in\mathbb{R}^{Q}$ be the mean-centered versions of $\mathbf{a}_{j,m}$ and $\widetilde{\mathbf{b}}_{j,m}$. STOI averages their normalized correlations:
\begin{equation}
 \mathrm{STOI}
 =\frac{1}{JU}\sum_{j=1}^{J}\sum_{m=1}^{U}
 \frac{(\mathbf{a}^{\circ}_{j,m})^{\top}\mathbf{b}^{\circ}_{j,m}}
 {\|\mathbf{a}^{\circ}_{j,m}\|_2\|\mathbf{b}^{\circ}_{j,m}\|_2}.
 \label{eq:metric_stoi}
\end{equation}
Higher values indicate better preservation of the temporal envelopes associated with intelligibility.

\textbf{ESTOI.}
Extended STOI~\citep{jensen2016estoi} incorporates correlations across frequency bands to account for temporally modulated interference. For each segment $m$, let $\mathbf{A}_m,\mathbf{B}_m\in\mathbb{R}^{J\times Q}$ collect the reference and enhanced envelopes. Each row is mean-centered and normalized to unit Euclidean norm, followed by the same operations on each column. Denoting the resulting matrices by $\overline{\mathbf{A}}_m,\overline{\mathbf{B}}_m\in\mathbb{R}^{J\times Q}$, the score is
\begin{equation}
 \mathrm{ESTOI}
 =\frac{1}{UQ}\sum_{m=1}^{U}
 \left\langle\overline{\mathbf{A}}_m,\overline{\mathbf{B}}_m\right\rangle_F,
 \label{eq:metric_estoi}
\end{equation}
where $\langle\cdot,\cdot\rangle_F$ denotes the sum of elementwise products. The score averages the similarity of the normalized spectral patterns over all segments; higher values indicate better predicted intelligibility.

We computed STOI and extended STOI (ESTOI) scores using the Python \texttt{pystoi} package, supplying the reference and enhanced signals at $16$~kHz.

\textbf{DNSMOS.}
DNSMOS~\citep{reddy2021dnsmos} is a learned predictor of human speech-quality ratings. It estimates quality from spectral features of the enhanced speech and requires no clean reference. The original predictor was trained with human mean opinion scores and a multistage self-teaching procedure. We used the DNSMOS P.808 model checkpoint \texttt{model\_v8.onnx} and reported its predicted P.808 mean opinion score (MOS), with higher values indicating better predicted perceptual quality.

\textbf{CER.}
We measured recognition accuracy by transcribing the enhanced speech with Whisper~\citep{whisper2023}. Let $n_s,n_d,n_i\in\mathbb{N}_0$ denote the numbers of character substitutions, deletions, and insertions in the minimum-edit alignment with the reference transcript, and let $n_r\in\mathbb{N}_{>0}$ be the number of reference characters. Character error rate is
\begin{equation}
 \mathrm{CER}=\frac{n_s+n_d+n_i}{n_r}\times100\%.
 \label{eq:metric_cer}
\end{equation}
Lower CER indicates fewer transcription errors relative to the reference transcript. We used OpenAI Whisper large with the language set to Chinese and the default transcription and decoding settings. Both reference and hypothesis transcripts were converted to Simplified Chinese using OpenCC, followed by Unicode NFKC normalization, lowercasing, and removal of characters in Unicode categories P (punctuation), Z (separators), and C (other, including control and formatting characters). Character substitutions, deletions, and insertions were obtained through utterance-level Levenshtein alignment.

\textbf{Aggregation across test conditions.}
The means in Table~\ref{tab:mean_performance} \revblue{give equal weight to all $13$ test conditions. Six conditions varied the SNR at a fixed SIR, six varied the SIR at a fixed SNR, and one combined the lowest SNR and SIR.} Mean CER was the arithmetic mean of the $13$ condition-level error rates. \revblue{Tables~\ref{tab:fixed_sir} and~\ref{tab:fixed_snr} report the individual results for the SNR and SIR sweeps, respectively, while Table~\ref{tab:extreme_performance} reports the results under the joint interference condition.}

\textbf{Efficiency.}
Parameter counts are reported in millions \revblue{and} MACs in billions, \revblue{using} the \revblue{profiling settings} in Section~\ref{sec:evaluation}\revblue{. Inference time is reported in milliseconds and measured using the $3$-s protocol below}. Inference runtime was evaluated on an Intel Xeon Gold 5320 CPU (2.20 GHz) and a single NVIDIA GeForce RTX 4090 GPU using PyTorch 2.2.2 with CUDA 12.1 and cuDNN 8.9.2. The model was executed in eager evaluation mode under \texttt{torch.inference\_mode()}, using FP32 precision with automatic mixed precision and TF32 disabled. The inference batch size was 1. \revblue{Timing used} 3-s \revblue{recordings} sampled at 16 kHz\revblue{: EBEN received the BC waveform alone, while FocusMe and the AC--BC baselines, including MBENet, received the paired AC and BC waveforms}. PyTorch intra-op and inter-op thread counts were both set to 1, and the OpenMP and numerical-library thread limits were also set to 1. cuDNN autotuning was disabled. For each device and timing scope, 200 warm-up iterations were followed by 500 timed iterations on the same prerecorded segment. Wall-clock time was measured using \texttt{time.perf\_counter\_ns()}, with explicit CUDA synchronization immediately before and after each timed GPU call.

\section{Results under Individual Test Conditions}
\label{app:detailed_results}

\revblue{Tables~\ref{tab:fixed_sir} and~\ref{tab:fixed_snr} present the detailed performance of FocusMe and all seven baseline systems across the SNR and SIR sweeps, respectively. Within each condition, all systems were evaluated on the same $100$ test examples using their respective input modalities. For each metric and condition, the best and second-best distinct scores are highlighted in bold and underlined, respectively, with tied scores sharing the same formatting.}

\subsection{Robustness to Environmental Noise}
\label{app:results_noise}

\begin{table}[!t]
  \centering
  \caption{Performance under varying environmental noise, with SIR fixed at $10$~dB and SNR ranging from $-15$ to $15$~dB. Each SNR condition contained $100$ test mixtures shared by all models. Within each condition, bold and underlined values indicate the best and second-best distinct scores for each metric, respectively. Tied scores receive the same formatting; arrows indicate the preferred direction.}
  \label{tab:fixed_sir}
  \small
  \setlength{\tabcolsep}{3pt}
  \renewcommand{\arraystretch}{1.06}
  \begin{tabular*}{\textwidth}{@{\extracolsep{\fill}}llcccccc@{}}
    \toprule
    {SNR (dB)} & {Model} & {SI-SDR (dB)$\uparrow$} & {PESQ$\uparrow$} & {STOI$\uparrow$} & {ESTOI$\uparrow$} & {DNSMOS$\uparrow$} & {CER (\%)$\downarrow$} \\
    \midrule
    {$-15$} & \revblue{EBEN} & \revblue{0.04} & \revblue{1.35} & \revblue{0.70} & \revblue{0.55} & \revblue{\textbf{2.92}} & \revblue{74.43} \\
     & FCN & -3.05 & 1.08 & 0.56 & 0.30 & 2.26 & 96.52 \\
     & DCCRN & 0.60 & {1.57} & \underline{0.73} & \underline{0.60} & \revblue{2.56} & {55.48} \\
     & MMINet & \textbf{5.35} & 1.39 & 0.72 & 0.57 & 2.52 & 65.36 \\
     & VibVoice & -1.05 & 1.34 & 0.65 & 0.50 & 2.45 & 84.73 \\
     & \revblue{MBENet} & \revblue{\underline{5.06}} & \revblue{\underline{1.64}} & \revblue{0.71} & \revblue{0.59} & \revblue{2.62} & \revblue{\underline{55.10}} \\
     & DBMIF & -0.44 & 1.19 & 0.63 & 0.48 & 2.31 & 82.83 \\
     & \textbf{FocusMe} & {2.40} & \textbf{1.66} & \textbf{0.77} & \textbf{0.65} & {\underline{2.67}} & \textbf{41.57} \\
    \midrule
    {$-10$} & \revblue{EBEN} & \revblue{-0.24} & \revblue{1.33} & \revblue{0.67} & \revblue{0.52} & \revblue{\underline{2.88}} & \revblue{84.61} \\
     & FCN & 0.66 & 1.12 & 0.61 & 0.37 & 2.29 & 82.79 \\
     & DCCRN & 4.56 & {1.79} & \underline{0.78} & \underline{0.68} & {2.79} & \underline{38.83} \\
     & MMINet & {\underline{7.95}} & 1.48 & 0.76 & 0.61 & 2.63 & 47.36 \\
     & VibVoice & 3.32 & 1.53 & 0.72 & 0.59 & 2.56 & 59.94 \\
     & \revblue{MBENet} & \revblue{\textbf{8.07}} & \revblue{\underline{1.82}} & \revblue{0.77} & \revblue{0.66} & \revblue{2.86} & \revblue{39.38} \\
     & DBMIF & 3.41 & 1.33 & 0.70 & 0.56 & 2.37 & 67.03 \\
     & \textbf{FocusMe} & {6.14} & \textbf{1.90} & \textbf{0.82} & \textbf{0.72} & \textbf{2.89} & \textbf{30.52} \\
    \midrule
    {$-5$} & \revblue{EBEN} & \revblue{0.09} & \revblue{1.34} & \revblue{0.69} & \revblue{0.54} & \revblue{2.86} & \revblue{76.38} \\
     & FCN & 3.69 & 1.16 & 0.66 & 0.44 & 2.29 & 70.01 \\
     & DCCRN & 7.79 & \underline{2.03} & \underline{0.83} & \underline{0.73} & \underline{2.90} & {29.02} \\
     & MMINet & {\underline{9.63}} & 1.60 & 0.79 & 0.67 & 2.68 & 38.56 \\
     & VibVoice & 6.66 & 1.72 & 0.78 & 0.66 & 2.67 & 48.18 \\
     & \revblue{MBENet} & \revblue{\textbf{10.47}} & \revblue{1.97} & \revblue{0.81} & \revblue{0.72} & \revblue{\textbf{2.98}} & \revblue{\underline{28.62}} \\
     & DBMIF & 6.35 & 1.47 & 0.76 & 0.63 & 2.44 & 46.35 \\
     & \textbf{FocusMe} & {9.22} & \textbf{2.19} & \textbf{0.86} & \textbf{0.77} & \textbf{2.98} & \textbf{21.50} \\
    \midrule
    {$0$} & \revblue{EBEN} & \revblue{-0.29} & \revblue{1.34} & \revblue{0.69} & \revblue{0.53} & \revblue{2.90} & \revblue{90.46} \\
     & FCN & 6.61 & 1.23 & 0.72 & 0.52 & 2.35 & 43.44 \\
     & DCCRN & 10.71 & \underline{2.26} & \underline{0.87} & \underline{0.79} & {3.11} & {19.29} \\
     & MMINet & {11.62} & 1.71 & 0.83 & 0.72 & 2.76 & 25.93 \\
     & VibVoice & 9.70 & 1.92 & 0.83 & 0.73 & 2.94 & 28.44 \\
     & \revblue{MBENet} & \revblue{\textbf{12.85}} & \revblue{2.15} & \revblue{0.86} & \revblue{0.78} & \revblue{\underline{3.14}} & \revblue{\underline{18.64}} \\
     & DBMIF & 9.08 & 1.62 & 0.81 & 0.71 & 2.60 & 30.96 \\
     & \textbf{FocusMe} & {\underline{12.02}} & \textbf{2.44} & \textbf{0.90} & \textbf{0.82} & \textbf{3.17} & \textbf{15.07} \\
    \midrule
    {$5$} & \revblue{EBEN} & \revblue{0.13} & \revblue{1.34} & \revblue{0.69} & \revblue{0.53} & \revblue{2.88} & \revblue{76.16} \\
     & FCN & 8.80 & 1.30 & 0.75 & 0.59 & 2.43 & 23.06 \\
     & DCCRN & 13.00 & \underline{2.50} & \underline{0.90} & \underline{0.84} & {3.28} & {12.45} \\
     & MMINet & {13.30} & 1.87 & 0.87 & 0.74 & 2.86 & 16.01 \\
     & VibVoice & 12.03 & 2.14 & 0.87 & 0.79 & 3.12 & 18.03 \\
     & \revblue{MBENet} & \revblue{\textbf{14.80}} & \revblue{2.37} & \revblue{0.89} & \revblue{0.83} & \revblue{\textbf{3.35}} & \revblue{\underline{12.05}} \\
     & DBMIF & 11.14 & 1.74 & 0.85 & 0.76 & 2.72 & 19.16 \\
     & \textbf{FocusMe} & {\underline{14.28}} & \textbf{2.76} & \textbf{0.92} & \textbf{0.86} & {\underline{3.32}} & \textbf{9.38} \\
    \midrule
    {$15$} & \revblue{EBEN} & \revblue{-0.72} & \revblue{1.34} & \revblue{0.69} & \revblue{0.53} & \revblue{2.92} & \revblue{84.23} \\
     & FCN & 11.61 & 1.53 & 0.82 & 0.71 & 2.74 & 12.03 \\
     & DCCRN & {16.25} & \underline{2.94} & \underline{0.94} & \underline{0.90} & \underline{3.48} & {6.39} \\
     & MMINet & 16.03 & 2.19 & 0.93 & 0.86 & 3.10 & 6.47 \\
     & VibVoice & 15.07 & 2.51 & 0.93 & 0.88 & 3.34 & 8.22 \\
     & \revblue{MBENet} & \revblue{\textbf{18.02}} & \revblue{2.76} & \revblue{\underline{0.94}} & \revblue{\underline{0.90}} & \revblue{\textbf{3.49}} & \revblue{\underline{6.31}} \\
     & DBMIF & 14.12 & 2.03 & 0.91 & 0.84 & 2.96 & 8.96 \\
     & \textbf{FocusMe} & {\underline{17.62}} & \textbf{3.18} & \textbf{0.96} & \textbf{0.92} & \textbf{3.49} & \textbf{4.65} \\
    \bottomrule
  \end{tabular*}
\end{table}

\revblue{Table}~\revblue{\ref{tab:fixed_sir} shows that} FocusMe achieved the highest PESQ, STOI, \revblue{and} ESTOI \revblue{scores} and the lowest CER across all six \revblue{tested} SNRs from $-15$ to $15$~dB \revblue{at a fixed SIR of $10$}~\revblue{dB. It also achieved the highest DNSMOS at four of the six SNRs, including ties with MBENet at $-5$ and $15$~dB, and ranked second at $-15$ and $5$~dB}. At $-15$~dB SNR, \revblue{FocusMe} improved PESQ from \revblue{$1.64$} to $1.66$ and reduced CER from \revblue{$55.10\%$} to $41.57\%$ (\revblue{$13.53$} percentage points) compared with \revblue{MBENet}, the strongest baseline on \revblue{these two} metrics. These results \revblue{support} improved \revblue{speech} intelligibility and recognition under strong environmental noise.

\subsection{Robustness to Competing Speech}
\label{app:results_speech}

\begin{table}[!t]
  \centering
  \caption{Performance under varying competing speech, with SNR fixed at $10$~dB and SIR ranging from $-10$ to $15$~dB. Each SIR condition contained $100$ test mixtures shared by all models. Within each condition, bold and underlined values indicate the best and second-best \revblue{distinct scores} for each metric, respectively\revblue{. Tied scores receive the same formatting}; arrows indicate the preferred direction.}
  \label{tab:fixed_snr}
  \small
  \setlength{\tabcolsep}{3pt}
  \renewcommand{\arraystretch}{1.06}
  \begin{tabular*}{\textwidth}{@{\extracolsep{\fill}}llcccccc@{}}
    \toprule
    SIR~(dB) & Model & SI-SDR~(dB)$\,\uparrow$ & PESQ$\,\uparrow$ & STOI$\,\uparrow$ & ESTOI$\,\uparrow$ & DNSMOS$\,\uparrow$ & CER~(\%)$\,\downarrow$ \\
    \midrule
    {$-10$} & \revblue{EBEN} & \revblue{0.04} & \revblue{1.34} & \revblue{0.69} & \revblue{0.55} & \revblue{2.91} & \revblue{73.44} \\
     & FCN & -0.80 & 1.15 & 0.61 & 0.45 & 2.71 & 77.22 \\
     & DCCRN & 7.46 & \underline{2.12} & \underline{0.85} & \underline{0.78} & {3.12} & {20.59} \\
     & MMINet & {\underline{10.49}} & 1.65 & 0.82 & 0.72 & 2.81 & 23.55 \\
     & VibVoice & 5.47 & 1.79 & 0.80 & 0.72 & 2.91 & 30.62 \\
     & \revblue{MBENet} & \revblue{\textbf{11.71}} & \revblue{2.02} & \revblue{0.84} & \revblue{0.77} & \revblue{\textbf{3.20}} & \revblue{\underline{16.74}} \\
     & DBMIF & 3.42 & 1.34 & 0.73 & 0.64 & 2.60 & 44.92 \\
     & \textbf{FocusMe} & {9.42} & \textbf{2.27} & \textbf{0.87} & \textbf{0.81} & {\underline{3.18}} & \textbf{14.03} \\
    \midrule
    {$-5$} & \revblue{EBEN} & \revblue{-0.24} & \revblue{1.33} & \revblue{0.67} & \revblue{0.52} & \revblue{2.88} & \revblue{96.33} \\
     & FCN & 2.49 & 1.20 & 0.67 & 0.52 & 2.71 & 59.08 \\
     & DCCRN & 10.00 & \underline{2.35} & \underline{0.87} & \underline{0.81} & \underline{3.24} & {16.11} \\
     & MMINet & {\underline{11.98}} & 1.76 & 0.84 & 0.74 & 2.86 & 32.07 \\
     & VibVoice & 8.35 & 1.98 & 0.84 & 0.77 & 3.04 & 24.49 \\
     & \revblue{MBENet} & \revblue{\textbf{13.39}} & \revblue{2.26} & \revblue{0.86} & \revblue{0.80} & \revblue{\textbf{3.30}} & \revblue{\underline{13.74}} \\
     & DBMIF & 6.44 & 1.52 & 0.78 & 0.69 & 2.71 & 33.10 \\
     & \textbf{FocusMe} & {11.75} & \textbf{2.52} & \textbf{0.90} & \textbf{0.84} & \textbf{3.30} & \textbf{10.58} \\
    \midrule
    {$0$} & \revblue{EBEN} & \revblue{0.08} & \revblue{1.33} & \revblue{0.69} & \revblue{0.53} & \revblue{2.85} & \revblue{80.49} \\
     & FCN & 5.96 & 1.25 & 0.72 & 0.56 & 2.62 & 40.56 \\
     & DCCRN & 11.93 & \underline{2.51} & \underline{0.89} & \underline{0.83} & \underline{3.26} & {11.61} \\
     & MMINet & 12.88 & 1.84 & 0.86 & 0.77 & 2.85 & 13.39 \\
     & VibVoice & 10.51 & 2.15 & 0.86 & 0.79 & 3.08 & 19.84 \\
     & \revblue{MBENet} & \revblue{\textbf{14.68}} & \revblue{2.40} & \revblue{0.88} & \revblue{0.82} & \revblue{\textbf{3.28}} & \revblue{\underline{10.08}} \\
     & DBMIF & 9.05 & 1.65 & 0.82 & 0.73 & 2.71 & 21.13 \\
     & \textbf{FocusMe} & \underline{13.51} & \textbf{2.72} & \textbf{0.92} & \textbf{0.86} & \textbf{3.28} & \textbf{9.03} \\
    \midrule
    {$5$} & \revblue{EBEN} & \revblue{-0.29} & \revblue{1.34} & \revblue{0.68} & \revblue{0.53} & \revblue{2.89} & \revblue{80.31} \\
     & FCN & 8.48 & 1.33 & 0.76 & 0.61 & 2.60 & 25.69 \\
     & DCCRN & 13.31 & \underline{2.56} & \underline{0.91} & \underline{0.85} & \underline{3.34} & 11.02 \\
     & MMINet & 13.88 & 1.93 & 0.88 & 0.80 & 2.93 & 13.53 \\
     & VibVoice & 12.17 & 2.22 & 0.88 & 0.81 & 3.20 & 13.70 \\
     & \revblue{MBENet} & \revblue{\textbf{15.71}} & \revblue{2.48} & \revblue{0.90} & \revblue{0.84} & \revblue{\textbf{3.38}} & \revblue{\underline{9.08}} \\
     & DBMIF & 11.03 & 1.77 & 0.86 & 0.77 & 2.82 & 15.15 \\
     & \textbf{FocusMe} & \underline{14.82} & \textbf{2.84} & \textbf{0.93} & \textbf{0.88} & \textbf{3.38} & \textbf{8.27} \\
    \midrule
    {$10$} & \revblue{EBEN} & \revblue{0.13} & \revblue{1.34} & \revblue{0.69} & \revblue{0.53} & \revblue{2.88} & \revblue{78.90} \\
     & FCN & 10.61 & 1.41 & 0.78 & 0.65 & 2.60 & 13.43 \\
     & DCCRN & 15.02 & \underline{2.75} & \underline{0.92} & \underline{0.87} & 3.41 & \underline{7.52} \\
     & MMINet & 14.95 & 2.03 & 0.90 & 0.83 & 2.98 & 9.38 \\
     & VibVoice & 14.02 & 2.35 & 0.90 & 0.84 & 3.26 & 11.24 \\
     & \revblue{MBENet} & \revblue{\textbf{16.72}} & \revblue{2.62} & \revblue{\underline{0.92}} & \revblue{\underline{0.87}} & \revblue{\textbf{3.47}} & \revblue{8.73} \\
     & DBMIF & 13.00 & 1.87 & 0.88 & 0.81 & 2.84 & 10.67 \\
     & \textbf{FocusMe} & \underline{16.30} & \textbf{3.01} & \textbf{0.94} & \textbf{0.89} & \revblue{\underline{3.43}} & \textbf{6.47} \\
    \midrule
    {$15$} & \revblue{EBEN} & \revblue{-0.92} & \revblue{1.34} & \revblue{0.69} & \revblue{0.52} & \revblue{2.87} & \revblue{76.79} \\
     & FCN & 12.00 & 1.51 & 0.83 & 0.71 & 2.65 & 11.57 \\
     & DCCRN & 16.68 & \underline{2.87} & \underline{0.94} & \underline{0.89} & \revblue{3.44} & 6.50 \\
     & MMINet & 16.00 & 2.09 & 0.91 & 0.85 & 3.03 & 7.15 \\
     & VibVoice & 15.64 & 2.50 & 0.92 & 0.87 & 3.32 & \underline{6.34} \\
     & \revblue{MBENet} & \revblue{\textbf{17.93}} & \revblue{2.72} & \revblue{0.93} & \revblue{0.88} & \revblue{\textbf{3.47}} & \revblue{6.50} \\
     & DBMIF & 14.91 & 2.03 & 0.91 & 0.85 & 2.89 & 8.03 \\
     & \textbf{FocusMe} & \underline{17.71} & \textbf{3.13} & \textbf{0.95} & \textbf{0.91} & \underline{3.46} & \textbf{4.82} \\
    \bottomrule
  \end{tabular*}
\end{table}

\revblue{Table~\ref{tab:fixed_snr} shows that FocusMe achieved the highest PESQ, STOI, and ESTOI scores and the lowest CER across all six tested SIRs from $-10$ to $15$~dB at} a fixed SNR of $10$~dB\revblue{. For} DNSMOS, \revblue{it tied with MBENet for the highest score at $-5$, $0$,} and \revblue{$5$}~dB \revblue{and ranked second at the remaining three SIRs}. At $-10$~dB SIR, \revblue{FocusMe} reduced CER from \revblue{$16.74\%$} for \revblue{MBENet, the strongest baseline on this metric,} to $14.03\%$, a reduction of \revblue{$2.71$} percentage points. As the SIR increased to $15$~dB, FocusMe's CER decreased to $4.82\%$ and its SI-SDR increased from $9.42$ to $17.71$~dB. These results \revblue{support improved speech intelligibility and recognition in} the \revblue{presence of} competing speech.

\FloatBarrier
\subsection{Spectrogram Comparison}
\label{app:spectrograms}

\begin{figure}[!htbp]
  \centering
  \includegraphics[width=0.98\textwidth]{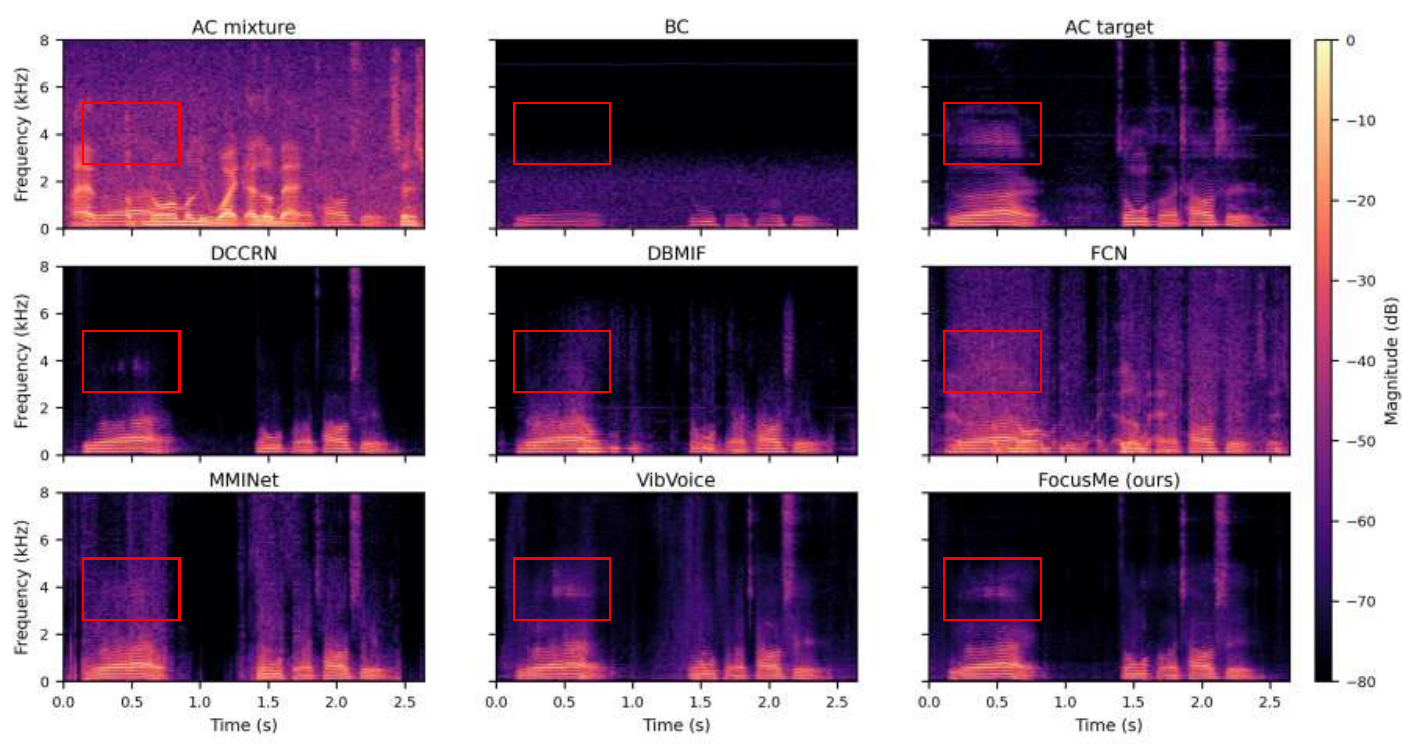}
  \caption{Enhanced spectra under interfering speech, with SNR fixed at $10$~dB and SIR at $-10$~dB. The AC mixture and the AC target are shown together with the BC input, which contains no interfering speech and environmental noise, followed by the six enhanced outputs.}
  \label{fig:spectrogram_speech}
\end{figure}

\begin{figure}[!htb]
  \centering
  \includegraphics[width=0.98\textwidth]{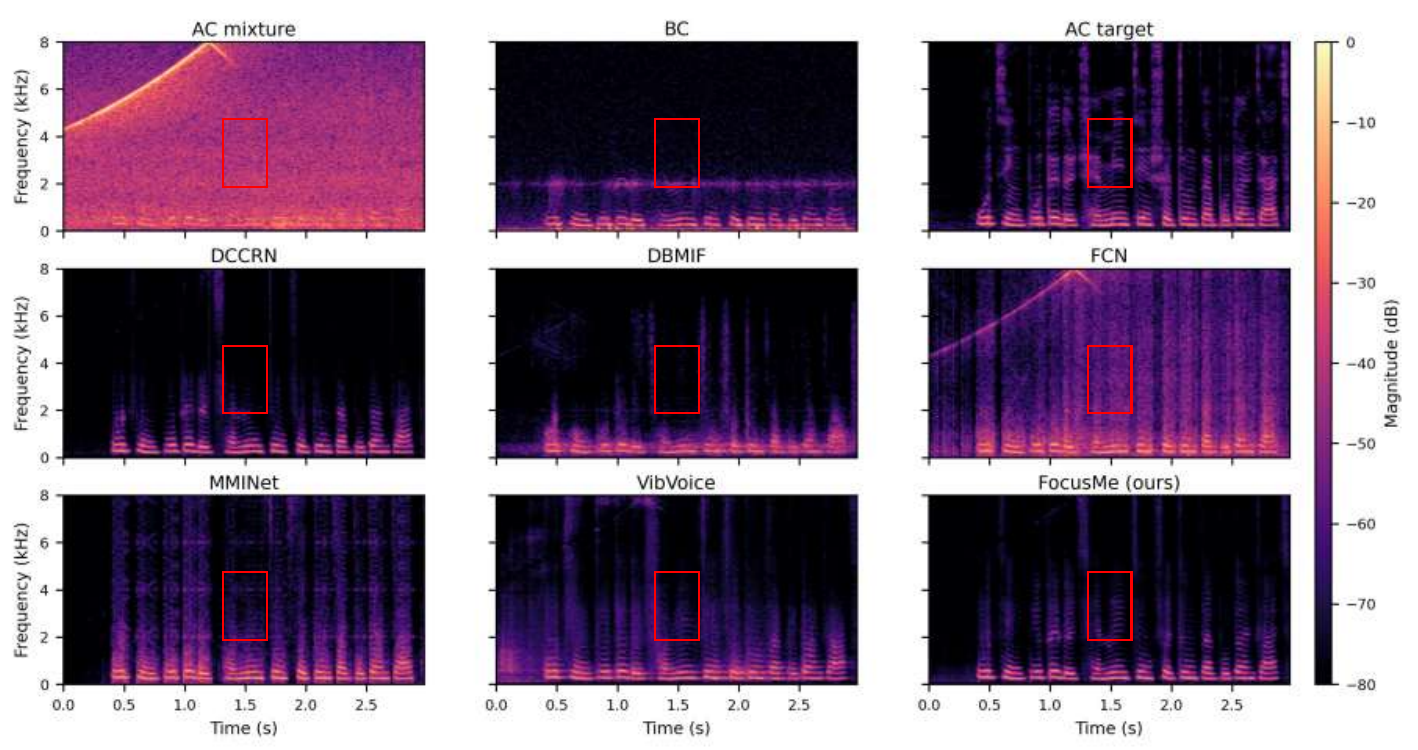}
  \caption{Enhanced spectra under environmental noise, with SNR fixed at $-15$~dB and SIR at $10$~dB. The AC mixture and the AC target are shown together with the BC input, which contains no interfering speech and environmental noise, followed by the six enhanced outputs.}
  \label{fig:spectrogram_noise}
\end{figure}

We compared the enhanced spectra with the clean AC reference for the same test utterance under two interference conditions. \revblue{Figures~\ref{fig:spectrogram_speech} and~\ref{fig:spectrogram_noise} show six enhanced outputs: DCCRN, DBMIF, FCN, MMINet, VibVoice, and FocusMe.} All panels in both figures share the same STFT settings and \revblue{magnitude} scale, \revblue{allowing direct comparison} with the reference, \revblue{mixture}, and \revblue{synchronized} BC input. The two conditions isolate the \revblue{interference} types examined in Tables~\ref{tab:fixed_sir} and~\ref{tab:fixed_snr}. \revblue{A separate real-world spectrogram comparison that includes EBEN and MBENet is provided in Figure~\ref{fig:real_world_subway} and discussed in Appendix~\ref{app:real_world_subway}.}

In both interfering speech (Figure~\ref{fig:spectrogram_speech}) and environmental noise scenarios (Figure~\ref{fig:spectrogram_noise}), the AC mixture reveals that target speech is heavily masked by the interfering source and ambient noise. In contrast, the BC signal concentrates its energy predominantly below $1$~kHz—tracing the temporal envelope of the target speech—which indicates that BC recordings capture voiced target segments while offering negligible information at higher frequencies. FocusMe effectively retains distinct target harmonics while suppressing energy from both interference and noise. Conversely, DCCRN suffers from high-frequency harmonic attenuation above $2$~kHz along with degraded fricatives, whereas other baseline models (DBMIF, FCN, MMINet, and VibVoice) excessively smooth spectral details, obscuring the underlying formant structures.

\section{\revblue{Evaluation in Real-World Application Scenarios}}
\label{app:real_world}

\revblue{We complement the controlled benchmark with recordings acquired using an AC--BC headset. We examine two aspects of practical use separately: speech enhancement in a real noisy environment, and sensitivity to wearer motion and changes in headset contact.}

\subsection{\revblue{Recording Setup}}
\label{app:real_world_setup}

\begin{figure}[!htb]
  \centering
  \includegraphics[width=0.45\textwidth]{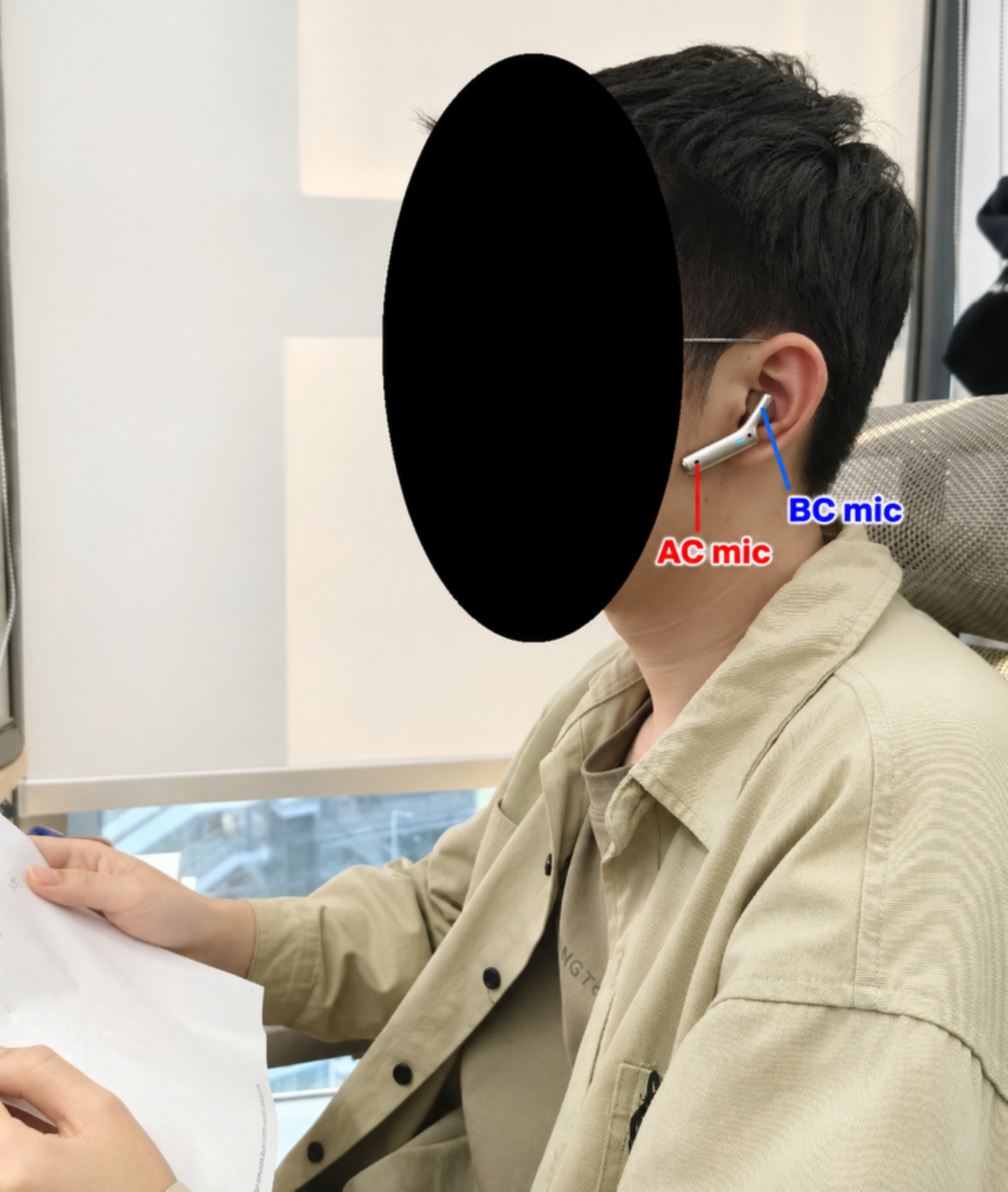}
  \caption{\revblue{Data-collection snapshot with the AC and BC microphone locations marked on the headset. A custom application captures the raw signals from both sensors. The wearer's face is obscured.}}
  \label{fig:real_world_setup}
\end{figure}

\revblue{We used a headset equipped with both air-conduction and bone-conduction microphones and developed an application to capture the raw AC and BC signals for subsequent model evaluation. Figure~\ref{fig:real_world_setup} shows a snapshot of data collection, with the AC and BC microphone locations annotated.} 

\revblue{For each condition in which the wearer speaks, the wearer reads a reference text of approximately $300$ words. We compute word error rate (WER) by comparing the transcription of the enhanced speech with its corresponding reference text, as defined in Equation~\ref{eq:real_world_wer}. Normal wearing while speaking serves as the reference condition for the motion and headset-manipulation comparisons. The walking condition with a silent wearer and interfering speech is evaluated separately for interference suppression.}

\FloatBarrier
\subsection{\revblue{Speech Enhancement in a Noisy Environment}}
\label{app:real_world_subway}

\revblue{To examine enhancement under real environmental noise, we recorded a speech segment in a subway environment using the headset and acquisition application. The AC and BC signals were captured in the presence of the surrounding noise. This recording provides a real noisy-environment case study, separate from the motion and wearing-condition tests in Appendix~\ref{app:real_world_motion}.}

\revblue{Figure~\ref{fig:real_world_subway} compares the captured AC and BC signals with the enhanced outputs for the same recording. The AC input contains strong background noise that obscures speech harmonics, while the BC input shows low-frequency voiced structure with limited detail at higher frequencies. This comparison examines how the models suppress the background noise and recover speech structure from these complementary inputs.}

\revblue{Among the AC--BC systems shown, FocusMe exhibits clearer mid-frequency speech structure while substantially attenuating the background noise. In the red-boxed region, its harmonic bands extend further into the mid-frequency range and remain more distinct than those of the other AC--BC outputs. DCCRN, VibVoice, and MBENet show weaker or less continuous harmonic detail in this region, while DBMIF and MMINet retain more residual noise that makes individual harmonics less distinct. These observations suggest that FocusMe retains more structured mid-frequency speech information in this subway example.}

\revblue{The BC-only EBEN produces substantial additional mid- and high-frequency content, with prominent vertical spectral patterns extending beyond the visible bandwidth of the BC speech. However, In informal listening to this recording, the EBEN output exhibited artificial-sounding components and a noticeable change in the speaker's timbre, consistent with spectral hallucination. This perceptual observation highlights that the generated spectral content does not necessarily correspond to true spectral content.}

\begin{figure}[!htb]
  \centering
  \includegraphics[width=\textwidth]{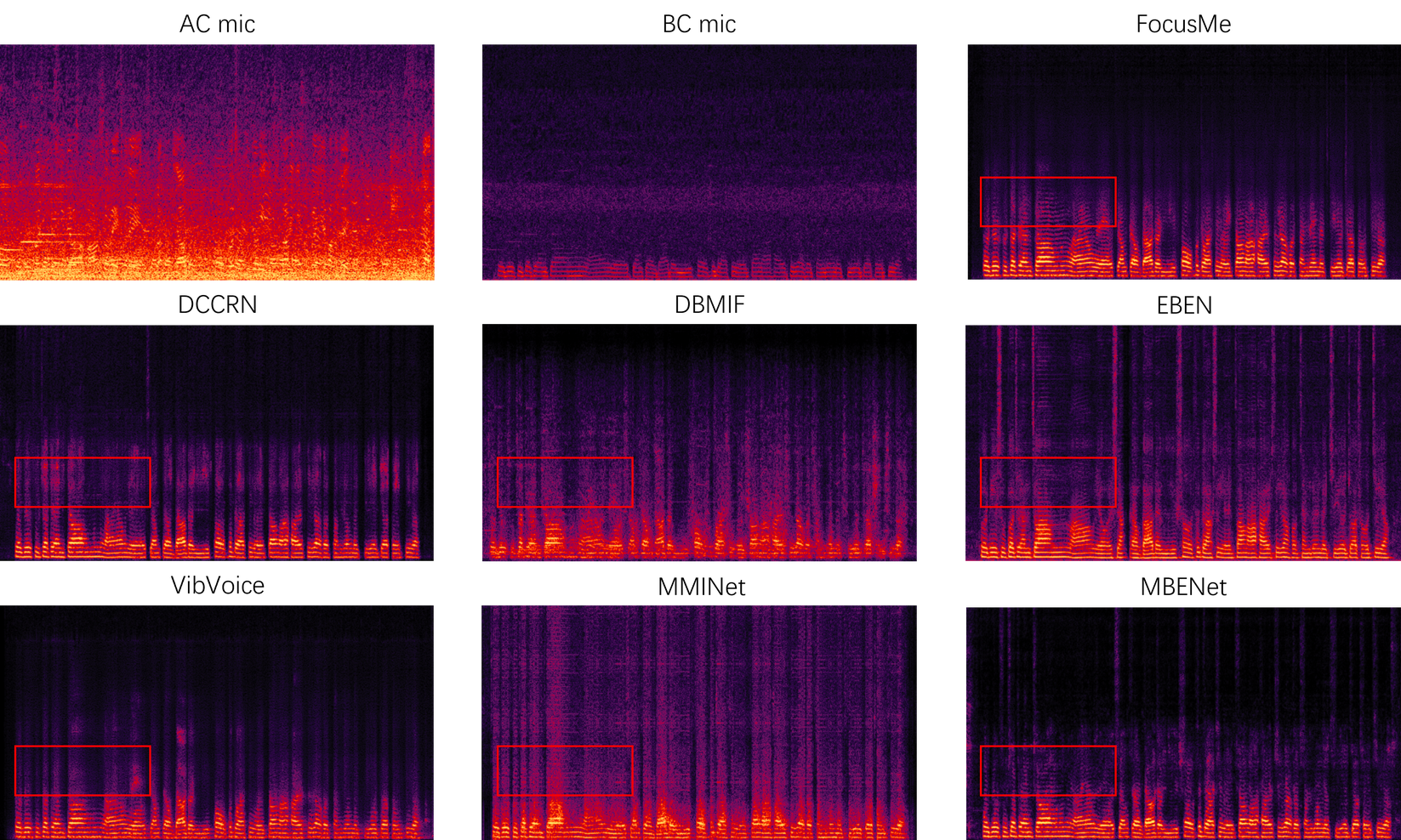}
  \caption{\revblue{Spectrogram comparison on the same real subway recording. From left to right: top row, AC input, BC input, and FocusMe; middle row, DCCRN, DBMIF, and EBEN; bottom row, VibVoice, MMINet, and MBENet. Time increases horizontally and frequency vertically. Red boxes mark corresponding mid-frequency regions for comparing harmonic structure. EBEN uses only BC input; the other enhancement systems use both AC and BC.}}
  \label{fig:real_world_subway}
\end{figure}

\FloatBarrier
\subsection{\revblue{Effects of Motion and Wearing Conditions}}
\label{app:real_world_motion}

\revblue{We examine speech preservation during motion and headset contact, interference suppression when the wearer is silent, and sensitivity to loose wearing. The first comparison uses four speaking conditions: (a) normal wearing, (b) head movement, (c) walking, and (d) touching the headset by hand. We evaluate each condition with only the target speaker active and with the target and an interfering speaker speaking concurrently. Normal wearing serves as the reference within each speech condition.}

\begin{figure}[!htb]
  \centering
  \includegraphics[width=\textwidth]{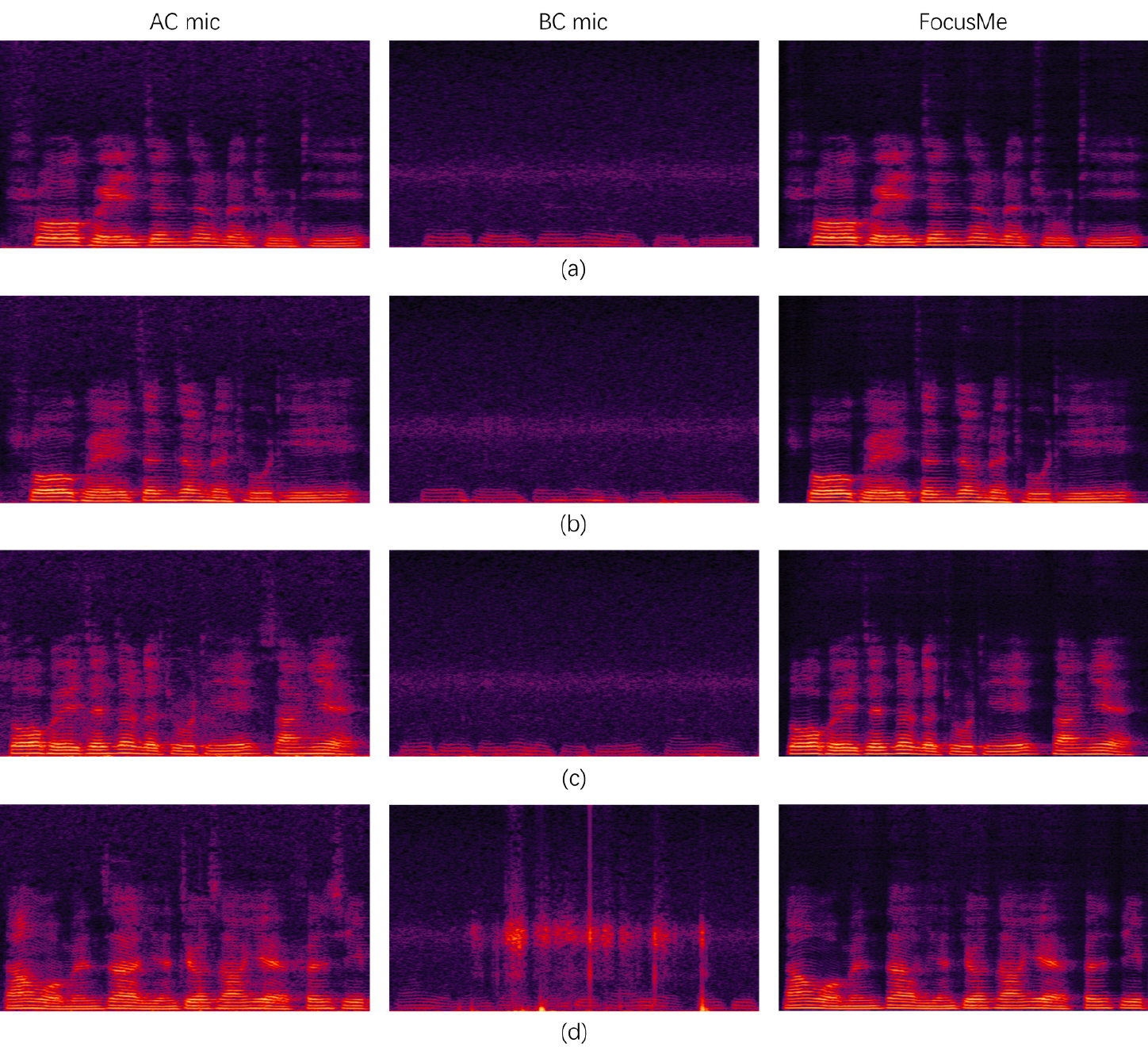}
  \caption{\revblue{Speech enhancement under four motion and contact conditions. Rows (a)--(d) show normal wearing while speaking, head movement while speaking, walking while speaking, and touching the headset by hand while speaking, respectively. Columns show the AC input, BC input, and FocusMe output. Time increases horizontally and frequency vertically.}}
  \label{fig:real_world_conditions}
\end{figure}

\revblue{\textbf{Speech preservation during motion and headset contact.}}
\revblue{Figure~\ref{fig:real_world_conditions} shows the AC input, BC input, and FocusMe output for the four speaking conditions. Rows (a)--(d) follow the order above. The output retains the main harmonic patterns during head movement and walking. In the headset-touching example, the BC input contains pronounced localized transients, while the output retains speech harmonics with less prominent transient structure. These examples illustrate speech preservation despite changes in the BC observation.}

\begin{samepage}
\revblue{\textbf{Word error rate.}}
\revblue{We evaluate recognition accuracy against the approximately $300$-word reference text for each recording. Reference and hypothesis transcripts use consistent text normalization and word tokenization. Let $S_w$, $D_w$, and $I_w$ denote the numbers of word substitutions, deletions, and insertions, respectively, and let $N_w$ denote the number of words in the reference transcript. We compute}
\begin{equation}\revisionmath
  \mathrm{WER}=\frac{S_w+D_w+I_w}{N_w}\times100\%.
  \label{eq:real_world_wer}
\end{equation}
\end{samepage}
\revblue{Table~\ref{tab:real_world_wer} compares FocusMe, unprocessed AC, MBENet, and EBEN on the same recordings across four usage conditions. These experiments were conducted in an otherwise quiet environment, with only the target speaker active or with concurrent target and interfering speech. The silent-wearer example has no target reference words and is excluded from this WER comparison.}

\begin{table}[!htbp]
  \centering
\caption{\revblue{WERs for FocusMe and the baselines on the same recordings under the four usage conditions in Figure~\ref{fig:real_world_conditions}. Recordings were collected in an otherwise quiet environment, with and without concurrent interfering speech. The lowest WER in each usage condition and speech setting is shown in bold, including ties.}}
  \label{tab:real_world_wer}
  \small
  \setlength{\tabcolsep}{5pt}
  \renewcommand{\arraystretch}{1.12}
  \begin{tabular*}{\textwidth}{@{\extracolsep{\fill}}llrr@{}}
    \toprule
    \revblue{Condition} & \revblue{Method}
      & \revblue{Target only}
      & \revblue{Target + interfering speech} \\
    & & \revblue{WER (\%)$\,\downarrow$}
      & \revblue{WER (\%)$\,\downarrow$} \\
    \midrule
    \revblue{(a) Normal wearing}
      & \revblue{Unprocessed AC}
      & \revblue{\textbf{0.35}} & \revblue{29.39} \\
    & \revblue{MBENet}
      & \revblue{1.07} & \revblue{7.88} \\
    & \revblue{EBEN}
      & \revblue{57.70} & \revblue{86.73} \\
    & \revblue{FocusMe}
      & \revblue{1.07} & \revblue{\textbf{4.30}} \\
    \midrule
    \revblue{(b) Head movement}
      & \revblue{Unprocessed AC}
      & \revblue{\textbf{2.15}} & \revblue{17.56} \\
    & \revblue{MBENet}
      & \revblue{\textbf{2.15}} & \revblue{\textbf{6.81}} \\
    & \revblue{EBEN}
      & \revblue{97.84} & \revblue{81.72} \\
    & \revblue{FocusMe}
      & \revblue{2.86} & \revblue{\textbf{6.81}} \\
    \midrule
    \revblue{(c) Walking}
      & \revblue{Unprocessed AC}
      & \revblue{2.86} & \revblue{9.31} \\
    & \revblue{MBENet}
      & \revblue{4.30} & \revblue{5.73} \\
    & \revblue{EBEN}
      & \revblue{92.47} & \revblue{60.21} \\
    & \revblue{FocusMe}
      & \revblue{\textbf{0.71}} & \revblue{\textbf{3.22}} \\
    \midrule
    \revblue{(d) Touching the headset}
      & \revblue{Unprocessed AC}
      & \revblue{2.51} & \revblue{\textbf{4.65}} \\
    & \revblue{MBENet}
      & \revblue{3.58} & \revblue{7.52} \\
    & \revblue{EBEN}
      & \revblue{74.55} & \revblue{92.11} \\
    & \revblue{FocusMe}
      & \revblue{\textbf{2.15}} & \revblue{\textbf{4.65}} \\
    \bottomrule
  \end{tabular*}
\end{table}

\begin{samepage}
\revblue{With only the target speaker active, FocusMe achieved the lowest WER during walking ($0.71\%$) and headset touching ($2.15\%$). Under normal wearing, it matched MBENet at $1.07\%$, while unprocessed AC yielded a lower WER of $0.35\%$. During head movement, FocusMe achieved a WER of $2.86\%$, compared with $2.15\%$ for both unprocessed AC and MBENet.}
\par
\end{samepage}

\begin{samepage}
\revblue{With concurrent interfering speech, FocusMe achieved the lowest or joint-lowest WER across all four usage conditions. It achieved the lowest WER under normal wearing ($4.30\%$) and during walking ($3.22\%$), matched MBENet during head movement ($6.81\%$), and matched unprocessed AC during headset touching ($4.65\%$). FocusMe also achieved lower WER than EBEN in all eight combinations of usage condition and speech setting, with all of its measured WERs remaining below $7\%$ on these recordings.}
\par
\end{samepage}

\begin{figure}[!htbp]
  \centering
  \includegraphics[width=\textwidth]{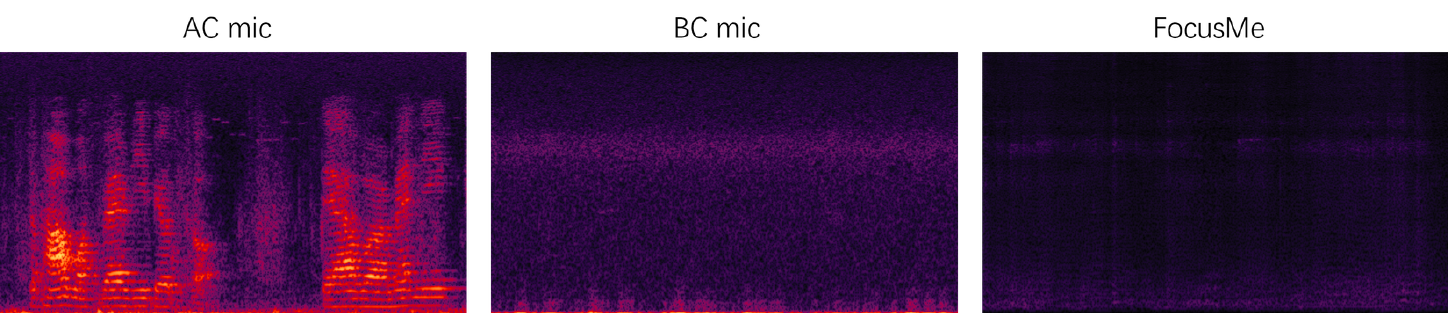}
  \caption{\revblue{Walking while the wearer remains silent and interfering speech is present. From left to right: AC input, BC input, and FocusMe output. This example evaluates suppression of interfering speech in the absence of target speech.}}
  \label{fig:real_world_walk_interference}
\end{figure}

\revblue{\textbf{Walking with a silent wearer and interfering speech.}}
\revblue{Figure~\ref{fig:real_world_walk_interference} examines whether FocusMe suppresses external speech while the wearer walks without speaking. The AC input contains pronounced speech harmonics, while the BC input includes low-frequency transients during walking. The FocusMe output largely suppresses the harmonic patterns visible in the AC input, leaving diffuse residual energy. This is consistent with interference suppression in the absence of target speech.}

\begin{figure}[!htb]
  \centering
  \includegraphics[width=\textwidth]{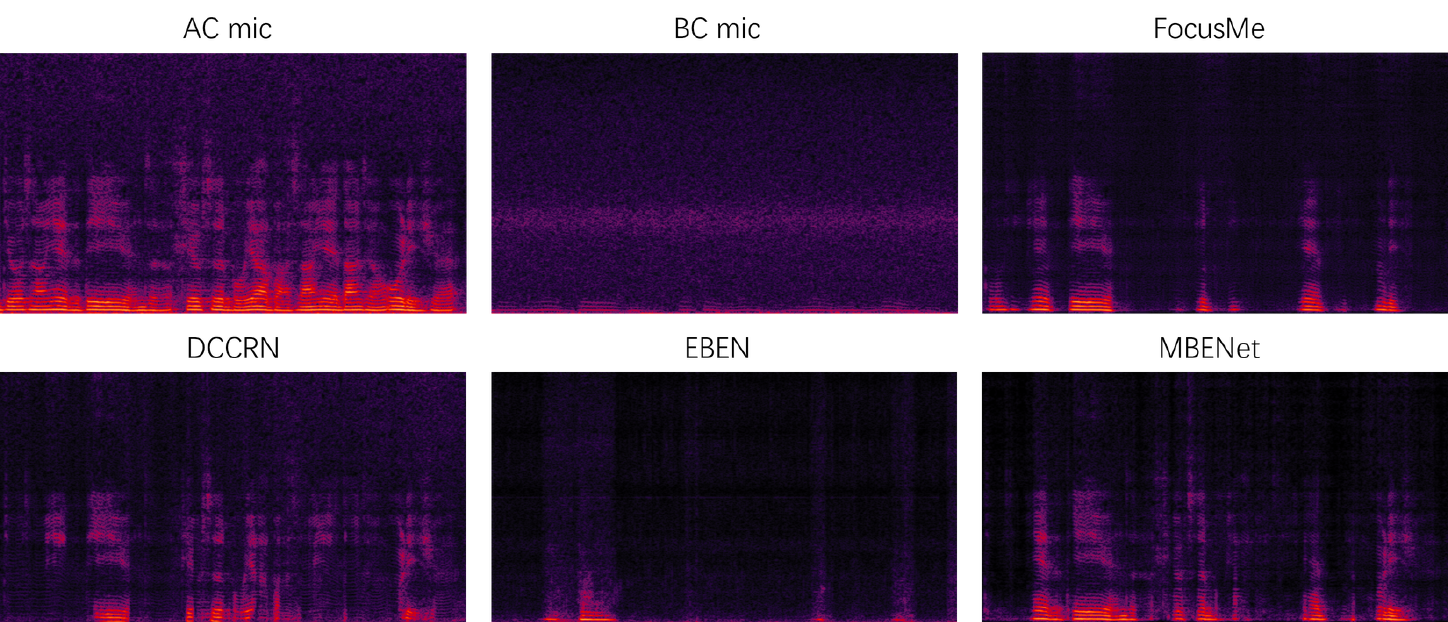}
  \caption{\revblue{Spectrogram comparison under loose wearing. From left to right: top row, AC input, BC input, and FocusMe; bottom row, DCCRN, EBEN, and MBENet. EBEN uses BC alone, while the other models use both AC and BC. All four outputs exhibit incomplete speech recovery in this example.}}
  \label{fig:real_world_loose}
\end{figure}

\revblue{\textbf{Loose wearing.}}
\revblue{We compare FocusMe, DCCRN, EBEN, and MBENet on a separate recording with the headset worn loosely to examine sensitivity to headset contact. Figure~\ref{fig:real_world_loose} presents the captured inputs and the enhanced outputs for this condition.}

\revblue{The loose-wearing BC input contains weak speech harmonics, and all four displayed models exhibit incomplete speech recovery. FocusMe preserves only intermittent speech fragments and attenuates several speech-active regions visible in the AC input. DCCRN and MBENet also show incomplete harmonic structure, while EBEN produces little clearly structured speech. These qualitative observations identify loose wearing as a challenging condition for all four displayed systems, including FocusMe.}
\FloatBarrier

\end{document}